\documentclass{cpbtex}

\usepackage{graphicx}
\usepackage{booktabs}
\usepackage{array}
\usepackage{xcolor}
\usepackage{placeins}
\graphicspath{{figs/}}

\newcommand{\E}{\operatorname{E}}
\newcommand{\Var}{\operatorname{Var}}

\newcommand{\ii}{\mathrm{i}}

\makeatletter
\renewcommand{\@seccntformat}[1]{\csname the#1\endcsname.\hspace{-.4cm}\quad}
\makeatother
\begin{document}

\title{Logarithmic Bias at Low First-Harmonic SNR in X-ray Grating Interferometry}

\author{Longchao Men$^{1,2}$, Peiyuan Guo$^{1,2}$, Jincheng Lu$^{1,2}$, and Yan Xu$^{3}$,\\
Hongxia Yin$^{3}$, Zhenchang Wang$^{3}$, Li Zhang$^{1,2}$, and Zhentian Wang$^{1,2}$\thanks{Corresponding author. E-mail: wangzhentian@tsinghua.edu.cn}\\
$^{1}$Department of Engineering Physics, Tsinghua University,\\
Beijing 100084, China\\
$^{2}$Key Laboratory of Particle and Radiation Imaging (Tsinghua University),\\
Ministry of Education, Beijing 100084, China\\
$^{3}$Department of Radiology, Beijing Friendship Hospital,\\
Capital Medical University, Beijing 100069, China}

\date{\today}
\maketitle

\begin{abstract}
In X-ray grating interferometry, low fringe visibility can reduce the first-harmonic amplitude of a phase-stepping curve to the noise level even when the mean transmitted intensity (DC component) retains a high signal-to-noise ratio (SNR).  To quantify how noise biases the dark-field projection in this regime, we evaluate the expected logarithm of the measured amplitude under the Rice distribution.  The resulting log-Rice model gives closed-form expressions for the biases in the absorption, first-harmonic and dark-field projections across the full range of first-harmonic SNRs.  Wave-optical simulations with photon counting noise and repeated measurements of an aluminium step wedge show that a positive bias in the sample log amplitude accounts for most of the dark-field underestimation at low first-harmonic SNR.  The model also predicts how local contrast declines as the dark-field response approaches saturation.  Retaining 99\% of local dark-field contrast requires a first-harmonic SNR of at least $3.035$.  These results guide exposure selection by specifying the minimum photon count needed to meet prescribed targets for both contrast retention and absolute bias.

\end{abstract}


\section{Introduction}

X-ray dark-field imaging uses small-angle scattering to probe microstructure below the spatial resolution of the imaging system~\cite{Pfeiffer2008}.  The strength of the dark-field signal depends on the size of microstructure~\cite{stroblGeneralSolutionQuantitative2014a,menStructureDecompositionQuantitative2026}.  In the lung, the numerous air--tissue interfaces of the alveoli give rise to a strong dark-field signal.  A grating-based digital radiography system developed for the human chest captures both dark-field and attenuation images of the lungs in a single scan.  In a clinical study with this system, the reduction in the dark-field signal associated with alveolar wall destruction enabled the detection and grading of emphysema~\cite{willerXrayDarkfieldChest2021}.  To localise such changes in three dimensions, a human-scale dark-field computed tomography (CT) prototype was built by integrating a grating interferometer into a clinical CT gantry~\cite{viermetzDarkfieldComputedTomography2022}.  Guo~\textit{et~al.}~\cite{guoOptimizationXrayDarkfield2025} subsequently developed a method for optimising the parameters of such systems to maximise the contrast-to-noise ratio between normal and diseased alveoli.  Meanwhile, single-energy material decomposition enables dark-field CT systems to quantify the composition of solid samples that exhibit negligible small-angle scattering~\cite{Men2026}.  Together, these advances broaden the scope of dark-field imaging beyond the lung and bring the technique closer to routine clinical use.

\begin{figure}[htbp]
 \centering
 \includegraphics[width=\linewidth]{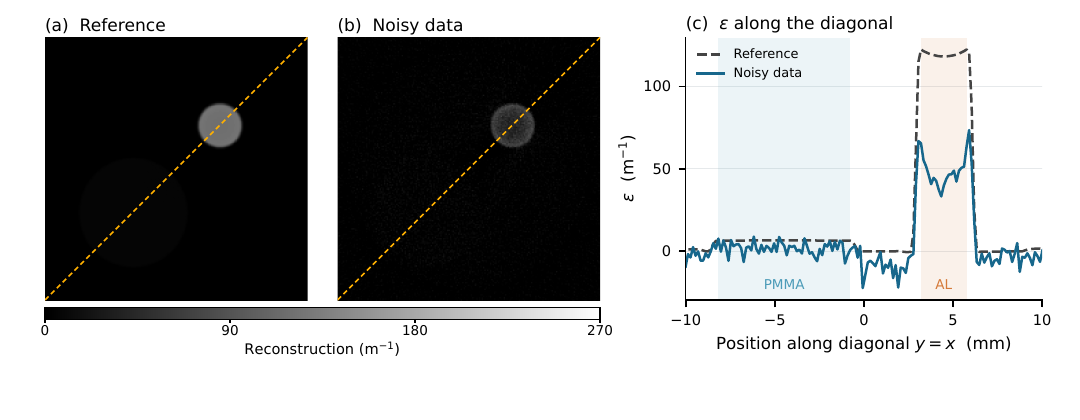}
 \caption{(color online) Finite-count bias in dark-field CT.  (a) Noise-free reference reconstruction.  (b) Reconstruction from noisy data.  (c) Profiles along the diagonal $y=x$ for the noise-free reference (dashed line) and the reconstruction from noisy data (solid line).  The shaded bands indicate the interiors of the PMMA and Al regions.}
 \label{fig:ct-demo}
\end{figure}

Grating interferometry is one of several approaches to X-ray dark-field imaging.  Small-angle scattering in the sample blurs the interference fringes, reducing their visibility~\cite{Pfeiffer2008}.  This visibility is the ratio of the first-harmonic amplitude to the mean intensity (DC component) of the phase-stepping curve.  The negative logarithm of the sample-to-reference visibility ratio gives the dark-field projection used for CT reconstruction~\cite{wangQuantitativeGratingbasedXray2009}.  The accuracy of this projection depends on both the imaging geometry and noise in the phase-stepping data.  In human-scale CT, analytical reconstruction can remove artifacts caused by the dependence of the dark-field signal on sample position relative to the gratings~\cite{guoAnalyticalReconstructionHumanscale2025}.  During signal retrieval, measurement noise can bias estimates of both the first-harmonic amplitude and fringe visibility~\cite{Ji2017,Wang2025}.  The subsequent logarithmic transformation is nonlinear, so fluctuations in these estimates also contribute to the bias in the measured projections.  This bias can in turn compromise the accuracy of both dark-field imaging and single-energy material decomposition, which rely on the same DC and first-harmonic projections~\cite{Men2026}.  In the wave-optical simulation shown in Fig.~\ref{fig:ct-demo}, for example, the CT reconstruction from noisy data underestimates the dark-field coefficient in both PMMA and aluminium (Al).  The underestimation is greater at the centre of the uniform Al insert than near its edges, producing the cupping artifact visible in the diagonal profile [Fig.~\ref{fig:ct-demo}(c)].

Noise propagation models describe how fluctuations in the photon counts at each phase step contribute to the variance of dark-field projections~\cite{Weber2011,wangRevisedNoiseModel2021,Chen2026}.  Through nonlinear signal retrieval, these fluctuations can also bias the dark-field projection [Fig.~\ref{fig:ct-demo}].  Second-order Taylor expansions relate the noise variance at each phase step to the bias in the estimated first-harmonic amplitude~\cite{Ji2017} and fringe visibility~\cite{Wang2025}.  The propagation of these biases through the subsequent logarithmic transformation was not investigated.  For the amplitude estimate, the Taylor approximation requires the noise standard deviation of each Fourier component to be small compared with the true first-harmonic amplitude.  The approximation therefore breaks down at low first-harmonic signal-to-noise ratios (SNRs).  Although Chabior~\textit{et~al.}~\cite{Chabior2011} modelled the measured first-harmonic amplitude with a Rice distribution and characterised dark-field noise in the high- and low-SNR limits, their analysis did not quantify how the bias in the dark-field projection varies with first-harmonic SNR.  A key step in predicting this bias is to determine how noise shifts the expected logarithm of the measured amplitude.  In diffusion magnetic resonance imaging, Salvador~\textit{et~al.}~\cite{Salvador2005} derived an analytical expression for this shift using the full Rice distribution.  However, a corresponding model is still needed to quantify projection bias in X-ray grating interferometry.

In this work, we derive a closed-form log-Rice model for the biases in the absorption, first-harmonic and dark-field projections across the full range of first-harmonic SNRs.  Simulations and experiments show that bias in the first-harmonic projection accounts for most of the observed dark-field underestimation.  The model also predicts how local contrast declines as the dark-field response approaches saturation.  These predictions yield separate first-harmonic SNR thresholds for limiting absolute bias and preserving local contrast.  The exposure needed to meet both criteria depends on how the sample affects the DC and first-harmonic SNRs.
\FloatBarrier

\section{Theory}

The DC component and the first harmonic of a phase-stepping curve can have substantially different signal-to-noise ratios (SNRs). Sample attenuation reduces both SNRs, while small-angle scattering further reduces the first-harmonic SNR by suppressing its amplitude. We derive the biases in the logarithmic projections of the DC component and the first-harmonic amplitude and demonstrate how these biases affect the dark-field response.

\subsection{\texorpdfstring{\enspace}{}Polychromatic projections}
\label{sec:physical-signals}

At a given detector pixel, we record a sample scan ($j=s$) and a reference scan ($j=r$) with the same incident spectrum and exposure per step.  Each scan samples one grating period at $K$ equally spaced phases $\theta_k=2\pi k/K$, with $k=0,\ldots,K-1$.  Let $a_{0,j}$ denote the mean count per step (DC component), and let $a_{1,j}$ and $\phi_j$ denote the amplitude and phase of the first harmonic.  The expected count $I_{j,k}$ and the polychromatic fringe visibility $\bar V_j$ are
\begin{subequations}
\begin{equation}
 I_{j,k}=a_{0,j}+a_{1,j}\cos(\theta_k+\phi_j),\qquad
 \bar V_j=\frac{a_{1,j}}{a_{0,j}}.
 \label{eq:psc}
\end{equation}
The expected total count in scan $j$ is $Ka_{0,j}$.

The DC component and the first harmonic weight the transmitted spectrum differently.  In the notation of Men \textit{et al.}~\cite{Men2026}, $\bar\Phi(E)$ is the detected reference spectrum averaged over the phase steps and $V(E)$ is the reference visibility at photon energy $E$.  Their product $\Omega(E)=\bar\Phi(E)V(E)$ is the coupling spectrum.

Along the X-ray path $L$ through the sample, the transmission at energy $E$ is $T(E)=\exp[-\int_L\mu(\mathbf r,E)\,\mathrm dl]$, where $\mu(\mathbf r,E)$ is the linear attenuation coefficient at position $\mathbf r$ and $\mathrm dl$ is the path element.  The visibility reduction factor due to small-angle scattering is $D(E)=\exp[-\int_L\epsilon(\mathbf r,\xi(E))\,\mathrm dl]$.  Here $\epsilon$ is the linear diffusion coefficient evaluated at the autocorrelation length $\xi(E)$ set by the photon energy and the interferometer geometry~\cite{stroblGeneralSolutionQuantitative2014a}. 

Let $\bar T$ and $\bar\Theta$ denote the sample-to-reference ratios of the DC level and first-harmonic amplitude, respectively.  The polychromatic visibility reduction factor $\bar D$ is the ratio of the sample visibility to the reference visibility.  We use a superscript $*$ for noiseless projections.  Taking the negative logarithms of the three ratios gives the absorption, first-harmonic attenuation, and dark-field projections
\begin{equation}
 \begin{aligned}
 p_0^*&=-\ln\bar T
 =-\ln\frac{a_{0,s}}{a_{0,r}}
 =-\ln\frac{\int \bar\Phi(E)T(E)\,\mathrm dE}{\int \bar\Phi(E)\,\mathrm dE},\\[3pt]
 p_1^*&=-\ln\bar\Theta
 =-\ln\frac{a_{1,s}}{a_{1,r}}
 =-\ln\frac{\int \Omega(E)T(E)D(E)\,\mathrm dE}{\int \Omega(E)\,\mathrm dE},\\[3pt]
 p_D^*&=-\ln\bar D
 =-\ln\frac{\bar V_s}{\bar V_r}
 =-\ln\frac{\bar\Theta}{\bar T}=p_1^*-p_0^*.
 \end{aligned}
 \label{eq:noiseless-projections}
\end{equation}
The DC component is attenuated by absorption alone, whereas the first harmonic is attenuated by both absorption and small-angle scattering~\cite{Men2026}.
\end{subequations}

\subsection{\texorpdfstring{\enspace}{}Fourier estimators and their noise statistics}
\label{sec:measurement-model}

Let $Y_{j,k}$ be the photon count measured at step $k$ of scan $j$.  We model the counts as independent across steps and scans, with the means specified by Eq.~\eqref{eq:psc}.  Let $\E$, $\Var$, and $\operatorname{Cov}$ denote expectation, variance, and covariance over repeated measurements.  Under Poisson counting statistics,
\begin{subequations}
\begin{equation}
 Y_{j,k}\sim\mathrm{Poisson}(I_{j,k}),\qquad
 \E(Y_{j,k})=\Var(Y_{j,k})=I_{j,k}.
 \label{eq:poisson-counts}
\end{equation}

A hat denotes an estimate obtained from the measured counts.  The Cartesian components of the first harmonic are $c_j=a_{1,j}\cos\phi_j$ and $d_j=a_{1,j}\sin\phi_j$.  Equation~\eqref{eq:psc} can thus be rewritten as $I_{j,k}=a_{0,j}+c_j\cos\theta_k-d_j\sin\theta_k$.  Summing over the $K$ phase steps gives the Fourier estimators
\begin{equation}
 \begin{aligned}
 \widehat c_j&=\frac{2}{K}\sum_k Y_{j,k}\cos\theta_k,&
 \widehat d_j&=-\frac{2}{K}\sum_k Y_{j,k}\sin\theta_k,\\
 \widehat a_{0,j}&=\frac{1}{K}\sum_k Y_{j,k},&
 \widehat a_{1,j}&=\sqrt{\widehat c_j^2+\widehat d_j^2}.
 \end{aligned}
 \label{eq:fourier-estimators}
\end{equation}
Substituting these estimates into Eq.~\eqref{eq:noiseless-projections} yields $\widehat p_0$, $\widehat p_1$, and $\widehat p_D=\widehat p_1-\widehat p_0$.

Fourier orthogonality ensures that $\widehat a_{0,j}$, $\widehat c_j$, and $\widehat d_j$ are unbiased.  As shown in Appendix~A [Eq.~\eqref{eq:weighted-moments}], the Poisson variances in Eq.~\eqref{eq:poisson-counts} give
\begin{equation}
 \begin{aligned}
 \Var(\widehat a_{0,j})&=\frac{a_{0,j}}{K}\equiv\sigma_{0,j}^2,\\[3pt]
 \Var(\widehat c_j)=\Var(\widehat d_j)&=\frac{2a_{0,j}}{K}\equiv\sigma_j^2,\\[3pt]
 \operatorname{Cov}(\widehat c_j,\widehat d_j)&=0.
 \end{aligned}
 \label{eq:fourier-moments}
\end{equation}
\end{subequations}
Weber \textit{et al.}~\cite{Weber2011} obtained the same expressions under the low-visibility approximation, in which the Poisson variance at each phase step is approximated by $a_{0,j}$.  The present derivation retains the phase dependence of the Poisson variance.  For $K\geq4$ equally spaced phase steps over one period, the terms proportional to $a_{1,j}$ cancel in the Fourier sums, making Eq.~\eqref{eq:fourier-moments} exact over the full range of fringe visibilities allowed by Eq.~\eqref{eq:psc}.

The linear DC estimate $\widehat a_{0,j}$ has standard deviation $\sigma_{0,j}$.  Since $\widehat a_{1,j}$ is the magnitude of a noisy vector [Eq.~\eqref{eq:fourier-estimators}], its standard deviation varies with $a_{1,j}$ even at a fixed DC level.  For the first harmonic, we therefore use the component $\epsilon_{\parallel,j}$ of the Fourier estimation error along the true harmonic vector $(c_j,d_j)$.  Its standard deviation $\sigma_j$ depends only on $a_{0,j}$ and $K$ [Appendix~A, Eq.~\eqref{eq:projected-noise}].  The DC and first-harmonic SNRs are thus defined as
\begin{subequations}
\begin{equation}
 \begin{aligned}
 \mathrm{SNR}_{0,j}&\equiv\frac{a_{0,j}}{\sigma_{0,j}}=\sqrt{Ka_{0,j}},\\[6pt]
 \mathrm{SNR}_{1,j}&\equiv\frac{a_{1,j}}{\sigma_j}=\bar V_j\sqrt{\frac{Ka_{0,j}}{2}}.
 \end{aligned}
 \label{eq:component-snrs}
\end{equation}
At high first-harmonic SNR, the amplitude error is $\widehat a_{1,j}-a_{1,j}\simeq\epsilon_{\parallel,j}$ to first order [Appendix~A, Eq.~\eqref{eq:amplitude-expansion}].  Equation~\eqref{eq:amplitude-taylor} then give $\sqrt{\Var(\widehat a_{1,j})}\simeq\sigma_j=\sqrt{2}\,\sigma_{0,j}$, in agreement with the high-SNR result of Chabior \textit{et al.}~\cite{Chabior2011}.

Both SNRs in Eq.~\eqref{eq:component-snrs} contain the factor $\sqrt{Ka_{0,j}}$.  The reduction in photon counts due to absorption therefore contributes a common factor of $\sqrt{\bar T}=\exp(-p_0^*/2)$ to the sample-to-reference SNR ratios.  Using Eq.~\eqref{eq:noiseless-projections}, we obtain
\begin{equation}
 \begin{aligned}
 \frac{\mathrm{SNR}_{0,s}}{\mathrm{SNR}_{0,r}}
 &=\sqrt{\bar T}=\exp\!\left(-\frac{p_0^*}{2}\right),\\[3pt]
 \frac{\mathrm{SNR}_{1,s}}{\mathrm{SNR}_{1,r}}
 &=\frac{\bar\Theta}{\sqrt{\bar T}}
 =\bar D\sqrt{\bar T}
 =\exp\!\left(-p_1^*+\frac{p_0^*}{2}\right)
 =\exp\!\left(-\frac{p_0^*}{2}-p_D^*\right).
 \end{aligned}
 \label{eq:deterministic-snr-ratios}
\end{equation}
\end{subequations}
The additional factor $\bar D=\exp(-p_D^*)$ accounts for the change in fringe visibility.  Beam hardening or small-angle scattering can thus reduce $\mathrm{SNR}_{1,s}$ to order unity even when $\mathrm{SNR}_{0,s}$ remains high.

Taking the magnitude of the vector $(\widehat c_j,\widehat d_j)$ introduces a positive bias in $\widehat a_{1,j}$~\cite{Ji2017}.  The relative amplitude bias increases as the first-harmonic SNR decreases.  To quantify the bias in the logarithmic projections, we next evaluate the expectations of $\ln\widehat a_{0,j}$ and $\ln\widehat a_{1,j}$.

\subsection{\texorpdfstring{\enspace}{}Bias of the logarithmic projections}
\label{sec:analytic-bias}

For each channel $i\in\{0,1,D\}$, define the projection bias as $b_{p_i}=\E(\widehat p_i)-p_i^*$.  Each projection subtracts the sample logarithm from the reference logarithm, so its bias is the difference between the corresponding shifts in the two mean logarithms. Assuming high DC SNR in both scans, we derive and compare two analytical predictions for the projection biases. The Taylor expansion requires high first-harmonic SNR, whereas the Rice distribution allows us to extend the analysis to the low first-harmonic SNR regime.

\subsubsection{\texorpdfstring{\enspace}{}Bias prediction from the Taylor expansion}
\label{sec:taylor-bias}

The Taylor prediction requires high SNR in both the DC component and the first harmonic for the sample and reference scans,
\begin{equation}
 \mathrm{SNR}_{0,j}^2=Ka_{0,j}\gg1,\qquad
 \mathrm{SNR}_{1,j}\gg1,\qquad j\in\{s,r\}.
 \label{eq:snr-boundary}
\end{equation}
Under these conditions, the positive bias in the first-harmonic amplitude~\cite{Ji2017} and the negative curvature of the logarithm make equal and opposite contributions to the mean log amplitude through second order.  For the unbiased DC estimate, only the curvature term contributes.  Subtracting the sample bias from the reference bias for each logarithm, as derived in Appendix~B, gives the Taylor prediction
\begin{equation}
 \begin{aligned}
 b_{p_0}^{\mathrm{Taylor}}
 &=\frac{\Var(\widehat a_{0,s})}{2a_{0,s}^2}
 -\frac{\Var(\widehat a_{0,r})}{2a_{0,r}^2}
 =\frac{1}{2K}\left(\frac{1}{a_{0,s}}-\frac{1}{a_{0,r}}\right),\\
 b_{p_1}^{\mathrm{Taylor}}&=0,\qquad
 b_{p_D}^{\mathrm{Taylor}}=-b_{p_0}^{\mathrm{Taylor}}.
 \end{aligned}
 \label{eq:highsnr-bias}
\end{equation}

\subsubsection{\texorpdfstring{\enspace}{}Bias prediction from the Rice distribution}
\label{sec:rice-bias}

The Rice prediction requires high DC SNR in both scans and allows the first-harmonic SNR to fall to order unity.  In this regime, we approximate the joint distribution of the two linear Fourier estimates by a bivariate Gaussian, as derived in Appendix~C.  With the covariance structure in Eq.~\eqref{eq:fourier-moments}, the conditions for the Rice model are
\begin{equation}
 \mathrm{SNR}_{0,j}^2=Ka_{0,j}\gg1,\qquad
 \begin{pmatrix}\widehat c_j\\ \widehat d_j\end{pmatrix}
 \approx \mathcal N\!\left(
 \begin{pmatrix}c_j\\ d_j\end{pmatrix},\,
 \sigma_j^2\mathbf I_2\right),\qquad j\in\{s,r\}.
 \label{eq:rice-conditions}
\end{equation}
Here $\mathcal N$ denotes a Gaussian distribution specified by its mean vector and covariance matrix, $\mathbf I_2$ is the $2\times2$ identity matrix, and $\sigma_j^2=2a_{0,j}/K$ is the variance of each Fourier component.  Under this approximation, the magnitude $\widehat a_{1,j}$ follows a Rice distribution~\cite{Rice1945,Chabior2011}.

The Rice distribution allows us to evaluate the expectation of the logarithmic amplitude analytically. Let $x_j=a_{1,j}^2/(2\sigma_j^2)=\mathrm{SNR}_{1,j}^2/2$ denote the ratio of the squared first-harmonic amplitude to the total noise variance of its two Cartesian components. As derived in Appendix~C [Eq.~\eqref{eq:rice-log-mean}], the logarithmic amplitude bias is $\frac12\Gamma(0,x_j)$~\cite{Salvador2005,TristanVega2012}, where $\Gamma(0,x)=\int_x^\infty e^{-q}\,\mathrm dq/q$ denotes the upper incomplete gamma function of order zero. Combining this result with the DC bias in Eq.~\eqref{eq:highsnr-bias} yields the log-Rice prediction
\begin{equation}
 \begin{aligned}
 b_{p_0}^{\mathrm{Rice}}
 &=b_{p_0}^{\mathrm{Taylor}},\\[6pt]
 b_{p_1}^{\mathrm{Rice}}
 &=\frac12\left[\Gamma(0,x_r)-\Gamma(0,x_s)\right]\\[4pt]
 &=\frac12\left[
 \Gamma\!\left(0,\frac{a_{1,r}^2}{\Var(\widehat c_r)+\Var(\widehat d_r)}\right)
 -\Gamma\!\left(0,\frac{a_{1,s}^2}{\Var(\widehat c_s)+\Var(\widehat d_s)}\right)
 \right]\\[4pt]
 &=\frac12\left[
 \Gamma\!\left(0,\frac{Ka_{0,r}\bar V_r^2}{4}\right)
 -\Gamma\!\left(0,\frac{Ka_{0,s}\bar V_s^2}{4}\right)
 \right],\\[6pt]
 b_{p_D}^{\mathrm{Rice}}
 &=b_{p_1}^{\mathrm{Rice}}-b_{p_0}^{\mathrm{Rice}}.
 \end{aligned}
 \label{eq:paired-rice-bias}
\end{equation}

Equation~\eqref{eq:deterministic-snr-ratios} gives $x_s/x_r=\exp(-p_0^*-2p_D^*)$. Since $\Gamma(0,x)$ decreases monotonically with $x$, the log-Rice model predicts a negative bias in $\widehat p_1$ whenever $x_s<x_r$. This bias accounts for the difference between the Taylor and log-Rice predictions for $b_{p_D}$. When the first-harmonic SNR is high in both scans, the asymptotic expansion $\Gamma(0,x)=e^{-x}x^{-1}[1+O(x^{-1})]$ gives
\begin{equation}
 \begin{aligned}
 b_{p_0}^{\mathrm{Rice}}-b_{p_0}^{\mathrm{Taylor}}&=0,\\
 b_{p_D}^{\mathrm{Rice}}-b_{p_D}^{\mathrm{Taylor}}
 &=b_{p_1}^{\mathrm{Rice}}-b_{p_1}^{\mathrm{Taylor}}\\
 &=\frac12[\Gamma(0,x_r)-\Gamma(0,x_s)]
 =O\!\left(\frac{e^{-x_r}}{x_r}+\frac{e^{-x_s}}{x_s}\right)
 \longrightarrow0.
 \end{aligned}
 \label{eq:rice-taylor-limit}
\end{equation}
Thus the log-Rice prediction approaches the Taylor result exponentially as both $x_s$ and $x_r$ increase.

\subsubsection{\texorpdfstring{\enspace}{}Dark-field response and saturation}
\label{sec:visibility-bias}

The dark-field response is defined as the expected value of the measured dark-field projection $\E(\widehat p_D)$ as a function of the noiseless projection $p_D^*$.  By definition, $\E(\widehat p_D)=p_D^*+b_{p_D}$.

In conventional X-ray image system, a high-SNR flat field is available as a fixed reference.  Averaging $M_r$ independent reference scans at each phase step reduces the reference DC variance by a factor of $M_r$ and increases the reference Rice parameter to $M_r x_r$.  Let $N_s=Ka_{0,s}$ denote the expected total photon count in the sample scan.  In the high-SNR reference limit $M_r x_r\to\infty$, the reference contributions to the projection biases vanish, and Eq.~\eqref{eq:paired-rice-bias} reduces to
\begin{equation}
 \begin{aligned}
 b_{p_0}^{\mathrm{Rice}}&=\frac{1}{2N_s},\\
 b_{p_1}^{\mathrm{Rice}}&=-\frac12\Gamma(0,x_s),\\
 b_{p_D}^{\mathrm{Rice}}&=-\frac12\Gamma(0,x_s)-\frac{1}{2N_s}.
 \end{aligned}
 \label{eq:fixed-background-bias}
\end{equation}

To isolate the effect of sample visibility on the dark-field response, the expected sample photon count $N_s$ and reference visibility $\bar V_r$ are held constant.  Under these conditions, the DC SNR remains unchanged, while the first-harmonic SNR decreases with increasing $p_D^*$ through $\bar V_s=\bar V_r e^{-p_D^*}$.  Equation~\eqref{eq:component-snrs} then gives
\begin{equation}
 \mathrm{SNR}_{1,s}=\bar V_r\sqrt{\frac{N_s}{2}}\,e^{-p_D^*},
 \qquad x_s=\frac{\mathrm{SNR}_{1,s}^2}{2}=\frac{N_s\bar V_r^2}{4}e^{-2p_D^*}.
 \label{eq:snr-pd-mapping}
\end{equation}
Adding the dark-field bias in Eq.~\eqref{eq:fixed-background-bias} to $p_D^*$ gives the mean response
\begin{equation}
 \E(\widehat p_D)\simeq p_D^*-\frac12\Gamma(0,x_s)-\frac{1}{2N_s}.
 \label{eq:mean-dark-field}
\end{equation}

As $p_D^*$ increases, $x_s$ decreases and the magnitude of the bias grows.  Eliminating $p_D^*$ between Eqs.~\eqref{eq:snr-pd-mapping} and~\eqref{eq:mean-dark-field} gives a form suitable for evaluating the limit,
\begin{equation*}
 \E(\widehat p_D)\simeq
 \frac12\ln\!\left(\frac{N_s\bar V_r^2}{4}\right)
 -\frac12\left[\ln x_s+\Gamma(0,x_s)\right]-\frac{1}{2N_s}.
\end{equation*}
As $p_D^*\to\infty$, $x_s\to0^+$ and the bracketed term tends to $-\gamma$, where $\gamma$ is the Euler--Mascheroni constant [Appendix~C, Eq.~\eqref{eq:rice-log-mean-derivation}].  For a fixed absorption projection $p_0^*$, the relations $\widehat p_1=\widehat p_D+\widehat p_0$ and $\E(\widehat p_0)\simeq p_0^*+1/(2N_s)$ yield the saturation values of both mean projections,
\begin{equation}
 \begin{aligned}
 p_{D,\mathrm{sat}}
 &\equiv\lim_{p_D^*\to\infty}\E(\widehat p_D)
 \simeq\frac12\left[\gamma+\ln\!\left(\frac{N_s\bar V_r^2}{4}\right)\right]-\frac{1}{2N_s},\\[4pt]
 p_{1,\mathrm{sat}}
 &\equiv\lim_{p_D^*\to\infty}\E(\widehat p_1)
 \simeq p_0^*+\frac12\left[\gamma+\ln\!\left(\frac{N_s\bar V_r^2}{4}\right)\right].
 \end{aligned}
 \label{eq:projection-saturation}
\end{equation}
As $a_{1,s}\to0$, the Rice density in Eq.~\eqref{eq:rice-amplitude-density} approaches a Rayleigh density, and the mean log amplitude depends only on $\sigma_s$.  

With the reference scan conditions and sample absorption held fixed, increasing small-angle scattering drives the sample visibility $\bar V_s$ toward zero.  The mean dark-field and first-harmonic projections then approach their respective saturation values in Eq.~\eqref{eq:projection-saturation}.

\subsubsection{\texorpdfstring{\enspace}{}Dark-field sensitivity and SNR requirements}
\label{sec:dark-field-snr-requirements}

As the dark-field response approaches saturation, a given increase in $p_D^*$ produces a progressively smaller increase in $\E(\widehat p_D)$.  To quantify this effect, we define the dark-field sensitivity $\eta$ as the local slope of the response curve at fixed $N_s$ and $\bar V_r$. Differentiating Eq.~\eqref{eq:mean-dark-field} using $\partial x_s/\partial p_D^*=-2x_s$ and $\mathrm d\Gamma(0,x)/\mathrm dx=-e^{-x}/x$ gives
\begin{equation}
 \eta\equiv\frac{\partial \E(\widehat p_D)}{\partial p_D^*}
 \simeq 1-e^{-x_s}
 =1-\exp\!\left(-\frac{\mathrm{SNR}_{1,s}^2}{2}\right).
 \label{eq:dark-field-sensitivity}
\end{equation}
For two regions with equal absorption, a small difference $\Delta p_D^*$ in their noiseless dark-field projections produces a difference of approximately $\eta\,\Delta p_D^*$ in their mean measured projections.  Thus, $\eta$ represents the fraction of local dark-field contrast retained in the mean measured projection.  This fraction approaches zero as the response saturates.

Let $\eta_0$ denote the minimum fraction of local dark-field contrast to be retained in the measured projection.  Imposing $\eta\geq\eta_0$ in Eq.~\eqref{eq:dark-field-sensitivity} yields the minimum first-harmonic SNR requirement
\begin{subequations}
\begin{equation}
 \mathrm{SNR}_{1,s}\geq\sqrt{-2\ln(1-\eta_0)},
 \qquad 0<\eta_0<1.
 \label{eq:snr-from-sensitivity}
\end{equation}
For a given sample visibility $\bar V_s$, this SNR requirement can be expressed in terms of the expected photon count.  Substituting $\mathrm{SNR}_{1,s}=\bar V_s\sqrt{N_s/2}$ from Eq.~\eqref{eq:component-snrs} into Eq.~\eqref{eq:snr-from-sensitivity} gives the minimum expected photon count in the sample scan,
\begin{equation}
 N_s^{\min}=\frac{-4\ln(1-\eta_0)}{\bar V_s^2}.
 \label{eq:count-from-sensitivity}
\end{equation}
\end{subequations}
The sample first-harmonic SNR thresholds for $50\%$ and $99\%$ contrast retention are $1.177$ and $3.035$, respectively.  At fixed $\bar V_r$, the count required to retain a given fraction of the contrast grows as $e^{2p_D^*}$.

The sensitivity criterion in Eq.~\eqref{eq:snr-from-sensitivity} quantifies the preservation of local dark-field contrast.  For two regions with the same expected photon count $N_s$, the DC bias term $-1/(2N_s)$ in Eq.~\eqref{eq:mean-dark-field} shifts both mean projections by the same amount and cancels in their difference.  Quantitative dark-field imaging also requires control of the absolute bias in each projection.  For a prescribed absolute bias tolerance $\delta$, Eq.~\eqref{eq:fixed-background-bias} gives
\begin{subequations}
\begin{equation}
 \left|b_{p_D}^{\mathrm{Rice}}\right|
 =\frac12\Gamma(0,x_s)+\frac{1}{2N_s}
 \leq \delta.
 \label{eq:absolute-bias-tolerance}
\end{equation}
At fixed $N_s$, the DC contribution imposes a lower bound of $1/(2N_s)$ on the absolute bias.  For $\delta>1/(2N_s)$, the monotonic decrease of $\Gamma(0,x_s)$ with $x_s$, together with $x_s=\mathrm{SNR}_{1,s}^2/2$, gives the minimum first-harmonic SNR required to satisfy Eq.~\eqref{eq:absolute-bias-tolerance},
\begin{equation}
 \mathrm{SNR}_{1,s}\geq
 \sqrt{2\,\Gamma^{-1}\!\left(0,\,2\delta-\frac{1}{N_s}\right)},
 \qquad \delta>\frac{1}{2N_s},
 \label{eq:snr-absolute-bias}
\end{equation}
\end{subequations}
where $\Gamma^{-1}(0,y)$ is the unique positive solution $x$ of $\Gamma(0,x)=y$ for $y>0$.  

At fixed $N_s$, the higher of the two thresholds in Eqs.~\eqref{eq:snr-from-sensitivity} and~\eqref{eq:snr-absolute-bias} sets the minimum first-harmonic SNR needed to preserve local dark-field contrast and limit the absolute bias.

\FloatBarrier

\section{Validation design}

The simulations and measurements used the symmetric Talbot--Lau geometry described by Men \textit{et al.}~\cite{Men2026}.  The sample was placed between the phase grating $G_1$ and the analyser grating $G_2$.  Table~\ref{tab:system-parameters} summarises the optical and acquisition parameters for the step wedges.

\begin{table}[htbp]
 \centering
 \caption{Simulated and experimental configurations for the step-wedge study.}
 \label{tab:system-parameters}
 \small
 \setlength{\tabcolsep}{3pt}
 \begin{tabular*}{\linewidth}{@{\extracolsep{\fill}}lcc@{}}
  \toprule
  Parameter & Simulation & Experiment\\
  \midrule
  Grating types ($G_0$, $G_1$, $G_2$) & \multicolumn{2}{c}{Absorption, $\pi$ phase shift, absorption}\\
  Pitch of each grating & \multicolumn{2}{c}{$4.8~\mu\mathrm{m}$}\\
  Duty cycle of each grating & \multicolumn{2}{c}{0.5}\\
  $G_0$--$G_1$ and $G_1$--$G_2$ distances & 140~mm each & $\simeq 140$~mm each\\
  Source--$G_0$ distance & 0~mm & 150~mm\\
  \midrule
  X-ray source & Polychromatic point source & Hamamatsu L12161-07 microfocus tube\\
  Tube voltage & 80~kVp & 80~kVp\\
  Exposure & Scaled photon counts & $375~\mu\mathrm{A}$, 1~s per frame\\
  Phase steps per period & 5 & 5\\
  \midrule
  Detector & Energy-integrating model & Gsense sCMOS (Photonic Science, UK)\\
  Native sensor array and pitch & --- & $4096\times4096$ pixels, $16.4~\mu\mathrm{m}$\\
  Detector sampling interval & $48~\mu\mathrm{m}$ & $32.8~\mu\mathrm{m}$ after $2\times2$ binning\\
  Samples per phase step & 400 pixels (1D) & $2048\times2048$ pixels\\
  \bottomrule
 \end{tabular*}
\end{table}

\subsection{\texorpdfstring{\enspace}{}Simulation}
\label{sec:simulation-design}

With a high-SNR reference, the log-Rice model predicts that reducing the photon count at fixed visibility increases the magnitude of both terms in the dark-field bias [Eq.~\eqref{eq:fixed-background-bias}].  At fixed sample count, a change in visibility affects only the first-harmonic term.  Two series of simulations with Al and PMMA step wedges tested these predictions.

Noise-free phase-stepping curves were generated using a one-dimensional wave-optical simulation framework~\cite{menStructureDecompositionQuantitative2026}.  The simulation assumed an effective point source in the $G_0$ plane and an 80~kVp X-ray spectrum generated with SpekCalc~\cite{poludniowskiSpekCalcProgramCalculate2009}.  Each simulated wedge consisted of ten uniform slabs with equally spaced thicknesses ranging from 1 to 10~mm for Al and from 3 to 30~mm for PMMA.  For each slab, the expected photon counts were averaged over the central 396 detector pixels at each of five equally spaced phase steps to obtain the sample and flat-field curves.

At fixed spectral shape, expected photon counts are proportional to exposure.  Scaling both noise-free curves by the same factor thus varies exposure while preserving fringe visibility and all three noiseless projections [Eqs.~\eqref{eq:psc} and~\eqref{eq:noiseless-projections}].

\textit{(i) Dark-field bias} (Secs.~\ref{sec:taylor-bias} and~\ref{sec:rice-bias}).  The exposure series tested the Taylor and log-Rice predictions for $b_{p_D}$ at fixed visibility [Eqs.~\eqref{eq:highsnr-bias} and~\eqref{eq:paired-rice-bias}].  For each slab, the mean flat-field count per phase step spanned 16 logarithmically spaced levels from 40 to $40\,000$ photons, rounded to two significant figures.

\textit{(ii) Dark-field sensitivity} (Secs.~\ref{sec:visibility-bias} and~\ref{sec:dark-field-snr-requirements}).  In the fixed-count series, exposure was adjusted for each slab to maintain $N_s=800$ at fixed $\bar V_r$.  The sample DC SNR thus remained constant while the first-harmonic SNR varied in proportion to $\bar V_s$ [Eq.~\eqref{eq:component-snrs}].  The mean dark-field projections were compared with the response predicted by Eq.~\eqref{eq:mean-dark-field}.  The fraction of contrast retained between the 7- and 9-mm Al slabs provided a finite-difference estimate of the local sensitivity $\eta$ [Eq.~\eqref{eq:dark-field-sensitivity}].

Monte Carlo (MC) trials simulated photon counting noise by drawing independent Poisson counts at each phase step, with means given by the scaled curves [Eq.~\eqref{eq:poisson-counts}].  Each of the 4096 independent trials per condition paired one sample scan with the pointwise average of $M_r=25$ flat-field scans at the same exposure.  Applying Eqs.~\eqref{eq:fourier-estimators} and~\eqref{eq:noiseless-projections} to the noisy and noise-free curves yielded $\widehat p_i$ and $p_i^*$, respectively.

For trials with positive DC and first-harmonic estimates in both curves, the MC bias $b_{p_i}^{\mathrm{MC}}$ was estimated as the mean of $\widehat p_i-p_i^*$~\cite{Morris2019}.  Two-sided Student-$t$ confidence intervals (CIs) were adjusted for 95\% simultaneous coverage using the Bonferroni method~\cite{Dunn1961}.  For each material, the adjustment covered all channels and conditions (480 comparisons in the exposure series and 30 in the fixed-count series).  Shifting the dark-field bias CI by $p_D^*$ gave the CI for the mean response.

To account for flat-field averaging, the bias predictions used the total reference count $M_r K a_{0,r}$ and Rice parameter $M_r x_r$ [Eqs.~\eqref{eq:highsnr-bias} and~\eqref{eq:paired-rice-bias}].  The log-Rice residual in units of the CI half-width $\mathrm{CI}_{95}$ is
\begin{equation}
 z=\frac{b_{p_D}^{\mathrm{MC}}-b_{p_D}^{\mathrm{Rice}}}{\mathrm{CI}_{95}}.
 \label{eq:mc-rice-residual}
\end{equation}
The predicted bias lies within the CI when $|z|\leq1$.

\subsection{\texorpdfstring{\enspace}{}Experiment}
\label{sec:validation-experiment}

\begin{figure}[htbp]
 \centering
 \includegraphics[width=\linewidth]{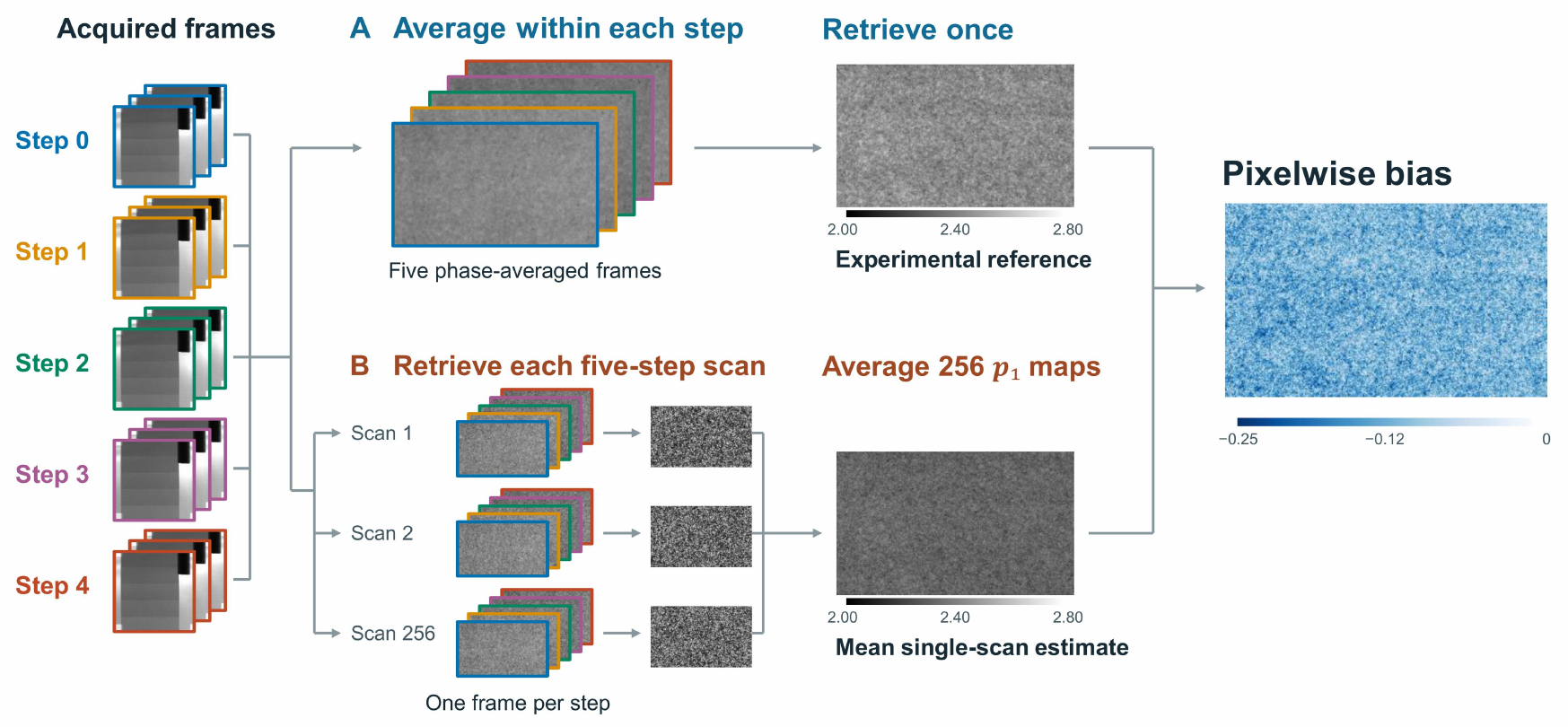}
 \caption{(color online) Experimental estimation of single-scan bias in the first-harmonic projection of 6~mm Al.  Averaging 256 frames at each phase step before retrieval yields the high-SNR reference $A$.  Averaging the 256 individually retrieved projections yields the estimated mean single-scan projection $B$.  The pixelwise difference $B-A$ gives the measured bias.}
 \label{fig:exp-workflow}
\end{figure}

The experiment tested the Taylor and log-Rice predictions for single-scan bias in the absorption, first-harmonic and dark-field projections [Eqs.~\eqref{eq:highsnr-bias} and~\eqref{eq:paired-rice-bias}].  Increasing the Al thickness from 2 to 10~mm in 2-mm increments reduced the first-harmonic SNR at fixed exposure (Table~\ref{tab:system-parameters}).  At each thickness, the bias was estimated from 256 sample scans and 256 background scans [Fig.~\ref{fig:exp-workflow}].

\begin{figure}[htbp]
 \centering
 \includegraphics[width=\linewidth]{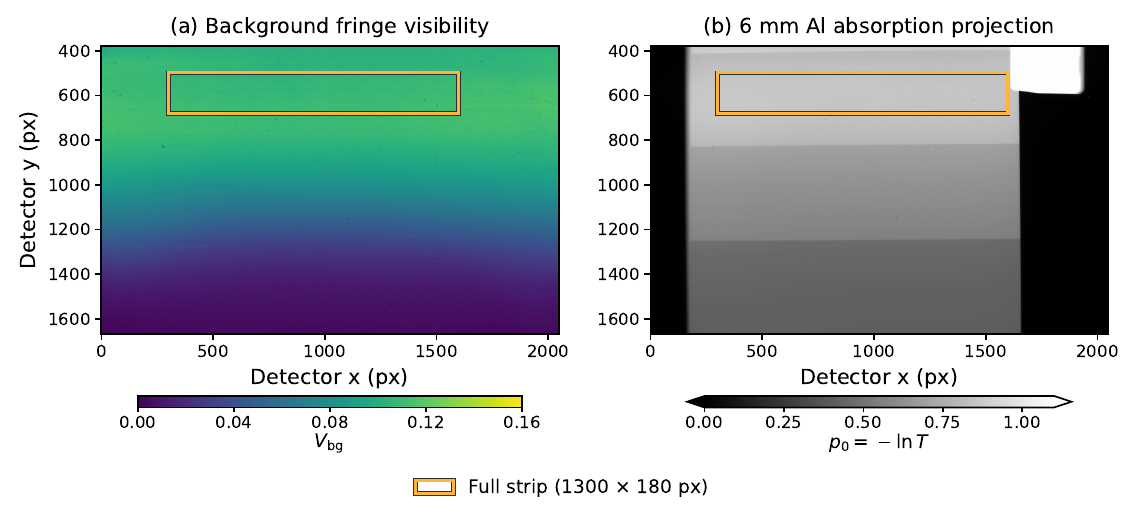}
 \caption{(color online) Detector region used for the experimental comparison.  (a) Background fringe visibility.  (b) Absorption projection of 6~mm Al.  The yellow rectangles mark the same ROI in both maps, with detector coordinates $300\leq x<1600$ and $500\leq y<680$.}
 \label{fig:exp-maps}
\end{figure}

After subtraction of the mean of 1000 dark frames, the signals were analysed in analog-to-digital units (ADU).  Within the linear range of the detector~\cite{Siewerdsen1997}, the gain cancels in both the logarithmic projections and the Rice parameter.  The same $1300\times180$-pixel region of interest (ROI) was used at all thicknesses [Fig.~\ref{fig:exp-maps}].

The same scans provided estimates of both terms in $b_{p_i}=\E(\widehat p_i)-p_i^*$ (Sec.~\ref{sec:analytic-bias}).  Averaging the 256 frames at each phase step before Fourier retrieval gave a high-SNR estimate $A$ of the noiseless projection $p_i^*$.  The mean $B$ of the 256 individually retrieved projections estimated $\E(\widehat p_i)$.  Averaging after retrieval reduced the statistical uncertainty in $B$ while preserving the single-scan bias.

Both estimates used the same background curve, averaged over 256 scans at each phase step.  Its contribution cancelled in $B-A$, the pixelwise bias estimate.

The theoretical predictions used the pixelwise means and variances of the Fourier coefficients across the 256 sample scans.  The single-scan Rice parameter in Eq.~\eqref{eq:paired-rice-bias} was estimated as
\begin{equation}
 h=\Var(\widehat c_s)+\Var(\widehat d_s),\qquad
 \widehat x_s=
 \frac{\langle\widehat c_s\rangle^2+\langle\widehat d_s\rangle^2-h/256}{h}.
 \label{eq:experimental-xs}
\end{equation}
Here, angle brackets denote scan averages and $h$ is the total noise variance of $\widehat c_s$ and $\widehat d_s$.  Subtracting $h/256$ removes the noise contribution to the squared magnitude of the mean Fourier vector.

Averaging 256 scans reduces the variance of each Fourier coefficient by a factor of 256 and increases the estimated Rice parameter to $256\widehat x_s$.  Subtracting the residual bias in $A$ from the single-scan bias using Eqs.~\eqref{eq:highsnr-bias} and~\eqref{eq:paired-rice-bias} yields the log-Rice prediction for $B-A$
\begin{equation}
 \begin{aligned}
 b_{p_0}^{(256)}&=\frac{(1-1/256)\Var(\widehat a_{0,s})}
 {2\langle\widehat a_{0,s}\rangle^2},\\
 b_{p_1}^{\mathrm{Rice}}&=\frac12\left[\Gamma(0,256\widehat x_s)-\Gamma(0,\widehat x_s)\right],\\
 b_{p_D}^{\mathrm{Rice}}&=b_{p_1}^{\mathrm{Rice}}-b_{p_0}^{(256)}.
 \end{aligned}
 \label{eq:experimental-rice-bias}
\end{equation}
The Taylor model gives the same DC bias, with $b_{p_1}^{\mathrm{Taylor}}=0$ and $b_{p_D}^{\mathrm{Taylor}}=-b_{p_0}^{(256)}$.  For each channel and thickness, the measured and predicted bias maps were compared in terms of their ROI means and the pixelwise mean absolute error (MAE) over the same valid pixels.

\FloatBarrier

\FloatBarrier

\section{Results}

\subsection{\texorpdfstring{\enspace}{}Simulation}
\label{sec:simulation-results}

\begin{figure}[htbp]
 \centering
 \includegraphics[width=0.8\linewidth]{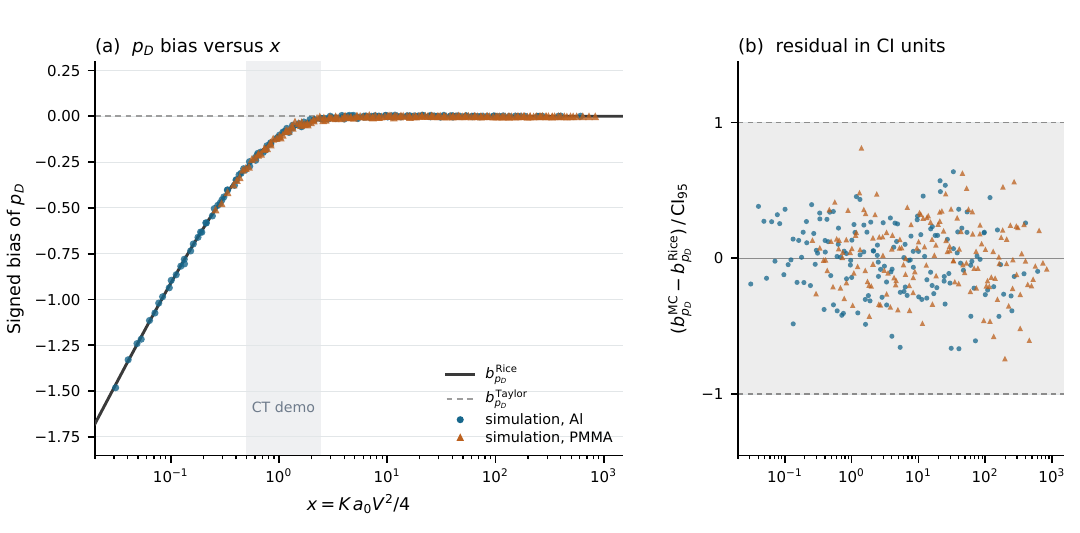}
 \caption{(color online) Dark-field bias in simulated Al (circles) and PMMA (triangles) step wedges.  (a) MC mean bias versus the sample Rice parameter $x_s$.  The solid curve shows the leading log-Rice term $-\tfrac12\Gamma(0,x_s)$.  The Taylor prediction lies near zero on this scale (dashed line).  The vertical band spans the 1st to 99th percentiles of $x_s$ for the CT rays in Fig.~\ref{fig:ct-demo} at 100 photons per phase step.  (b) Residuals for the full log-Rice prediction, including the DC and reference terms [Eq.~\eqref{eq:mc-rice-residual}].  The shaded region marks $|z|\leq1$.}
 \label{fig:step-wedge-bias}
\end{figure}

The dark-field bias followed a common curve for Al and PMMA when plotted against $x_s=\mathrm{SNR}_{1,s}^2/2$ [Fig.~\ref{fig:step-wedge-bias}(a)].  The bias was close to zero at high first-harmonic SNR and became increasingly negative as the first harmonic approached the noise level.  Averaging the flat fields made the reference term $\Gamma(0,M_r x_r)$ negligible throughout the exposure series.  The sample term $-\tfrac12\Gamma(0,x_s)$ in Eq.~\eqref{eq:paired-rice-bias} thus accounts for the shape of the curve.

The full log-Rice prediction lay within the simultaneous 95\% CIs for all 320 combinations of material, thickness and exposure [Fig.~\ref{fig:step-wedge-bias}(b)].  The Taylor prediction exceeded the upper confidence limit in 99 cases, all at $\mathrm{SNR}_{1,s}<2$.  At the lowest SNR, the MC bias was $-1.48$, compared with $-1.47$ from the log-Rice model and $-0.01$ from the Taylor expansion.

The range of $x_s$ sampled by most rays in the CT example overlaps the steep part of the bias curve [shaded band in Fig.~\ref{fig:step-wedge-bias}(a)].  At the same incident exposure, rays with lower first-harmonic SNR incur a larger negative bias.  This variation across rays is consistent with the cupping observed in uniform Al [Fig.~\ref{fig:ct-demo}(c)].

\FloatBarrier

\begin{figure}[htbp]
 \centering
 \includegraphics[width=\linewidth]{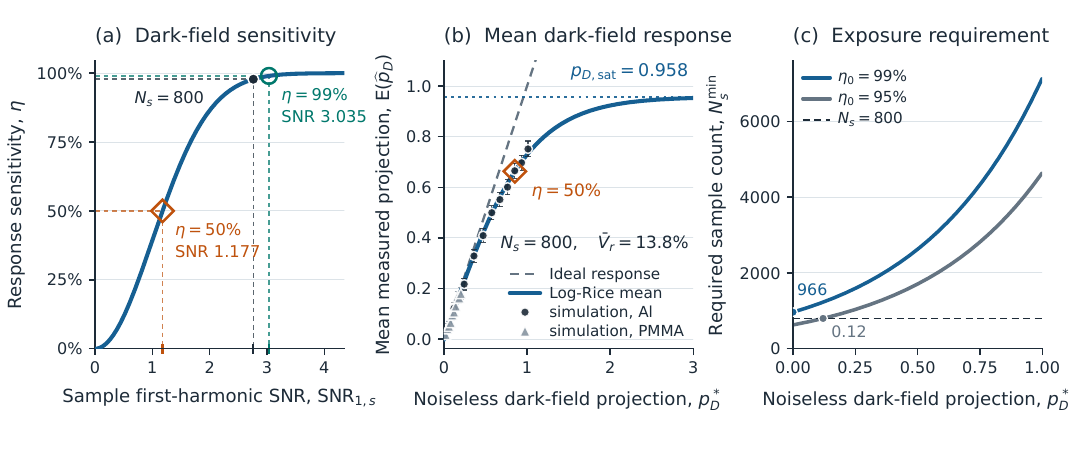}
 \caption{(color online) Dark-field response and photon count requirements at $\bar V_r=13.812\%$.  (a) Sensitivity versus first-harmonic SNR.  The filled circle marks $p_D^*=0$ at $N_s=800$ and the open circle marks $99\%$ contrast retention.  (b) MC means for Al (circles) and PMMA (triangles) at $N_s=800$, with simultaneous 95\% CIs.  The solid, dashed and dotted lines show the log-Rice prediction, ideal response and saturation level, respectively.  (c) Minimum expected sample counts for the indicated contrast fractions.}
 \label{fig:dark-field-response}
\end{figure}

At a fixed sample count of $N_s=800$, the mean dark-field response flattened as sample visibility decreased [Fig.~\ref{fig:dark-field-response}(b)].  The log-Rice prediction fell within the simultaneous 95\% CIs for all 20 slabs.  The vertical separation between the predicted and ideal responses measures the absolute bias in Eq.~\eqref{eq:absolute-bias-tolerance}, and the slope of the predicted response gives the fraction of local contrast retained.

The predicted slope fell to one half at $p_D^*\simeq0.85$ [Fig.~\ref{fig:dark-field-response}(a,b)].  For the 7- and 9-mm Al slabs, which straddled this point, the contrast between the MC mean projections was $57\%$ of the noiseless contrast.  Equation~\eqref{eq:mean-dark-field} predicts $50\%$ for the same pair.  Beyond the simulated range, the model predicts saturation at $p_{D,\mathrm{sat}}=0.958$ [Eq.~\eqref{eq:projection-saturation}].

At this sample count, the response retained at most $97.8\%$ of the local contrast for $p_D^*\geq0$ [Fig.~\ref{fig:dark-field-response}(a)].  Substituting $\bar V_s=\bar V_r e^{-p_D^*}$ into Eq.~\eqref{eq:count-from-sensitivity} gives the minimum expected sample count for a target sensitivity $\eta_0$ [Fig.~\ref{fig:dark-field-response}(c)],
\begin{equation*}
 N_s^{\min}(p_D^*,\eta_0)
 =\frac{-4\ln(1-\eta_0)}{\bar V_r^2}\,e^{2p_D^*}.
\end{equation*}
The required count thus grows exponentially with $p_D^*$.  At the same sample visibility, retaining $99\%$ of the local contrast requires $6.64$ times as many photons as retaining $50\%$.

\FloatBarrier

\subsection{\texorpdfstring{\enspace}{}Experiment}

\begin{figure}[htbp]
 \centering
 \includegraphics[width=\linewidth]{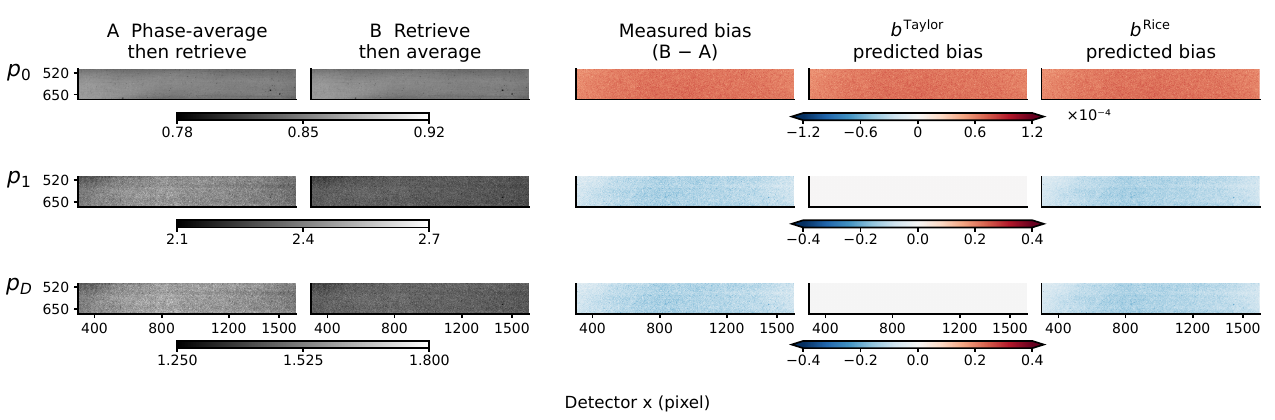}
 \caption{(color online) Single-scan bias in the absorption, first-harmonic and dark-field projections of 6~mm Al (top to bottom).  The first two columns show $A$ and $B$ as defined in Fig.~\ref{fig:exp-workflow}.  The remaining columns compare the measured bias $B-A$ with the Taylor and log-Rice predictions on a common colour scale within each row.}
 \label{fig:exp-order}
\end{figure}

For 6~mm Al, the first-harmonic and dark-field bias maps were nearly identical [Fig.~\ref{fig:exp-order}].  The mean bias over the ROI was approximately $-0.105$ for both projections and $+6.30\times10^{-5}$ for the absorption projection.  Since $\widehat p_D=\widehat p_1-\widehat p_0$, almost the entire first-harmonic bias carried over to the dark-field projection.

\FloatBarrier

The log-Rice model reproduced the negative shift in both projections.  For both $p_1$ and $p_D$, the pixelwise mean absolute error was $0.016$ for the log-Rice prediction and $0.105$ for the Taylor prediction.  The models share the same DC term, so the difference in accuracy arises from the first-harmonic term in Eq.~\eqref{eq:experimental-rice-bias}.

\begin{figure}[htbp]
 \centering
 \includegraphics[width=0.6\linewidth]{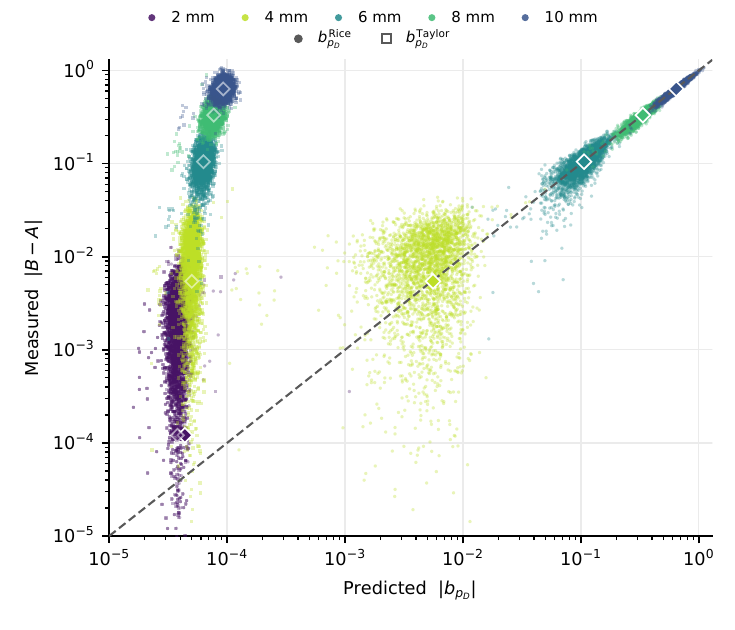}
 \caption{(color online) Measured versus predicted magnitudes of the dark-field bias for the Al thickness series.  Circles and squares show pixelwise log-Rice and Taylor predictions, respectively.  Colours identify thicknesses, diamonds mark the magnitudes of the ROI means, and the dashed line indicates equality.}
 \label{fig:exp-pd}
\end{figure}

The magnitude of the measured dark-field bias increased with Al thickness [Fig.~\ref{fig:exp-pd} and Table~\ref{tab:exp-bias}].  The two models gave similar predictions at 2~mm, where the first-harmonic SNR was highest.  From 4 to 10~mm, the log-Rice prediction was within $2.5\%$ of the measured ROI mean at each thickness.  The Taylor prediction followed the much smaller DC contribution.

The distributions measured through 10~mm of Al show why the predictions diverge (Appendix~D).  The DC signal remained well resolved as the first-harmonic SNR fell below unity.  In this regime, the Rice model predicts a positive shift in the mean log amplitude of the sample, which lowers both the first-harmonic and dark-field projections.

\FloatBarrier

\begin{table}[htbp]
 \centering
 \scriptsize
 \setlength{\tabcolsep}{4pt}
 \caption{Signed dark-field bias in the Al thickness series.  The measured values are ROI means of $B-A$.  The predicted values are means over the same pixels.}
 \label{tab:exp-bias}
 \begin{tabular}{c c c c}
  \toprule
  Al thickness & Measured & Log-Rice & Taylor\\
  \midrule
  2~mm  & $-1.21\times10^{-4}$ & $-4.38\times10^{-5}$ & $-3.79\times10^{-5}$\\
  4~mm  & $-5.440\times10^{-3}$ & $-5.573\times10^{-3}$ & $-5.019\times10^{-5}$\\
  6~mm  & $-0.10485$ & $-0.10630$ & $-6.303\times10^{-5}$\\
  8~mm  & $-0.33158$ & $-0.33523$ & $-7.707\times10^{-5}$\\
  10~mm & $-0.63380$ & $-0.64299$ & $-9.273\times10^{-5}$\\
  \bottomrule
 \end{tabular}
\end{table}
\FloatBarrier

\FloatBarrier

\section{Discussion}

In this work, we developed a log-Rice model to quantify the contributions of the DC component and the first harmonic to dark-field bias in X-ray grating interferometry.  Low fringe visibility can bring the sample's first harmonic of phase stepping curve close to the noise level even at high DC SNR.  The resulting bias in its log amplitude leads to systematic underestimation of the dark-field projection.  At fixed sample photon count and reference visibility, this underestimation grows with the noiseless projection, progressively reducing local contrast as the response approaches saturation.  The model yields separate first-harmonic SNR thresholds for a prescribed absolute bias tolerance and a target level of local contrast retention.  For a given sample visibility, exposure can be set to deliver the minimum photon count that meets both requirements.

A second-order Taylor expansion predicts a bias in the estimated first-harmonic amplitude~\cite{Ji2017}.  In dual phase grating interferometry, the same approach predicts biases in both amplitude and visibility estimates~\cite{Wang2025}.  For logarithmic projections, the contributions of amplitude bias and variance to the mean log amplitude cancel through second order [Eq.~\eqref{eq:single-side-log-bias}].  The Taylor prediction thus retains only the DC term, omitting the contribution that dominates the dark-field bias as the first harmonic weakens.  In their analysis of dark-field noise, Chabior~\textit{et~al.}~\cite{Chabior2011} used the Gaussian limit of the Rice distribution at high SNR and its Rayleigh limit at low SNR.  Here, we evaluate the mean log amplitude over the full Rice distribution to obtain the shift $\Gamma(0,x_j)/2$ for each scan [Eq.~\eqref{eq:rice-log-mean}].  Subtracting the sample shift from the reference shift yields a single closed-form expression for the first-harmonic contribution to dark-field bias [Eq.~\eqref{eq:paired-rice-bias}].  Under the Rice model, this expression is exact for all first-harmonic SNRs, including the transition between the two limits.  The analytical predictions agreed closely with both simulations and experimental measurements over the investigated SNR range [Figs.~\ref{fig:step-wedge-bias} and~\ref{fig:exp-pd}].

In experiments with a grating interferometer, Spindler~\textit{et~al.}~\cite{spindlerChoiceAutocorrelationLength2023} observed saturation of the dark-field signal as the fringe amplitude fell to the level of quantum noise.  Their saturation score identifies pixels where noise exceeds the remaining fringe amplitude.  They also noted that saturation affects the measurements before this threshold is reached.  The signal dependence of the bias provides a quantitative explanation for this phenomenon.  The mean dark-field response predicted by the log-Rice model [Eq.~\eqref{eq:mean-dark-field}] reproduces the flattening observed in Fig.~\ref{fig:dark-field-response}(b) and approaches a finite saturation value [Eq.~\eqref{eq:projection-saturation}].  Differentiating this response with respect to the noiseless projection at fixed sample photon count and reference visibility yields an analytical expression for dark-field sensitivity [Eq.~\eqref{eq:dark-field-sensitivity}], which quantifies the fraction of local contrast retained throughout the approach to saturation.  For a given sample visibility, this relation sets the minimum photon count required to retain a specified fraction of local contrast [Eq.~\eqref{eq:count-from-sensitivity}].

The present analysis also has implications for the optimisation of dark-field CT systems. Guo~\textit{et~al.}~\cite{guoOptimizationXrayDarkfield2025} employed the contrast-to-noise ratio (CNR) between normal and diseased alveoli to optimise dark-field CT for lung imaging. Our results show that photon noise affects both the noise level and the contrast itself through signal-dependent bias. Incorporating the log-Rice model into CNR calculations could therefore improve the prediction of imaging performance and guide the selection of system parameters.

In the future, quantitative dark-field CT will require methods to correct projection bias from a single phase-stepping scan per view.  M{\"a}kinen~\textit{et~al.}~\cite{makinenAdaptiveFilteringMethod2026} employed adaptive spatial filtering of phase-stepping images to improve the local SNR near saturation.  This approach suppressed streak artifacts in dark-field CT for better image quality without explicitly correcting for the systematic underestimation of dark-field projections. Kaeppler~\textit{et~al.}~\cite{Kaeppler2017} subtracted an estimate of the noise variance from the squared first-harmonic amplitude before calculating fringe visibility.  This correction reduced visibility bias and increased the standard deviation of the estimates.  Even an unbiased visibility estimate can yield a biased dark-field projection because the logarithm is nonlinear.  The log-Rice model provides a basis for correcting this bias directly in the projection domain.  Combining the measured DC and first-harmonic amplitudes with a calibrated detector noise model could yield local estimates of $N_s$ and $x_s$ for use in Eq.~\eqref{eq:fixed-background-bias}.  Near saturation, the predicted dark-field sensitivity [Eq.~\eqref{eq:dark-field-sensitivity}] could guide spatial regularisation to limit noise amplification.

\section{Conclusion}

The log-Rice model yields a closed-form expression for the bias in the logarithm of the first-harmonic amplitude across the full SNR range.  Simulations and experiments showed that this bias accounts for most of the dark-field underestimation when the first harmonic approaches the noise level, even at high DC SNR.  At fixed sample photon count and reference visibility, the underestimation grows with the noiseless dark-field projection, progressively reducing local contrast as the mean response approaches saturation.  For a given sample visibility, the model specifies the minimum photon count required to meet prescribed limits on absolute bias and loss of local contrast.  Future work will assess whether single-scan bias correction based on the log-Rice model can reduce cupping while preserving local contrast in dark-field CT.

\section*{Funding}
This study is supported in part by National Natural Science Foundation of China (No. 62227804), Beijing Natural Science Foundation (No. L232115) and National key research and development program of China (No. 2023YFC2605802).

\section*{Acknowledgment}
The authors thank all collaborators for their support in this work.

\section*{Data availability}
The data supporting the experimental results are available from the authors upon reasonable request.

\bibliographystyle{iopart-num}
\bibliography{ref}

\newpage
\FloatBarrier
\section*{Appendix A: Fourier noise statistics}
\setcounter{equation}{0}
\renewcommand{\theequation}{A\arabic{equation}}
\renewcommand{\theHequation}{A.\arabic{equation}}

The Fourier moments in Eq.~\eqref{eq:fourier-moments} follow from the phase dependence of the Poisson variance.  The derivation applies to either scan, with the index $j$ omitted.  At phase step $k$, Eqs.~\eqref{eq:psc} and~\eqref{eq:poisson-counts} give
\begin{equation*}
 \Var(Y_k)=\E(Y_k)=I_k=a_0+a_1\cos(\theta_k+\phi).
\end{equation*}
Since counts at distinct phase steps are independent, only terms with the same step index contribute to the covariance of two weighted sums.  For arbitrary weights $u_k$ and $v_k$,
\begin{equation*}
 \operatorname{Cov}\!\left(\sum_k u_kY_k,\sum_k v_kY_k\right)
 =\sum_k u_kv_k\Var(Y_k)=\sum_k u_kv_k I_k.
\end{equation*}
For the linear estimators in Eq.~\eqref{eq:fourier-estimators}, each weight is constant or varies as a sine or cosine of $\theta_k$.  The product $u_kv_k$ thus contains harmonics up to order two, and multiplication by $I_k$ raises the maximum order to three.  For $K\geq4$ equally spaced steps over a period, the phase factors $e^{\ii m\theta_k}$ with $\theta_k=2\pi k/K$ form a geometric series with ratio $e^{2\pi\ii m/K}\neq1$ for each of these three orders.  Thus
\begin{equation*}
 \sum_{k=0}^{K-1}e^{\ii m\theta_k}
 =\frac{1-e^{2\pi\ii m}}{1-e^{2\pi\ii m/K}}=0,
 \qquad m=1,2,3.
\end{equation*}
Taking real and imaginary parts shows that the cosine and sine sums vanish at each of these orders.  The first-order sums give $\sum_k I_k=Ka_0$.  The second-order sums and the double-angle identities yield
\begin{equation*}
 \sum_k\cos^2\theta_k=\sum_k\sin^2\theta_k=\frac K2,\qquad
 \sum_k\cos\theta_k\sin\theta_k=0.
\end{equation*}
With $I_k=a_0+c\cos\theta_k-d\sin\theta_k$, these orthogonality relations give the expectations of the three linear estimators in Eq.~\eqref{eq:fourier-estimators} as
\begin{equation*}
 \E(\widehat a_0)=\frac{1}{K}\sum_k I_k=a_0,\qquad
 \E(\widehat c)=\frac{2}{K}\sum_k I_k\cos\theta_k=c,\qquad
 \E(\widehat d)=-\frac{2}{K}\sum_k I_k\sin\theta_k=d.
\end{equation*}

For the DC estimate, setting $u_k=v_k=1/K$ in the covariance formula gives $\Var(\widehat a_0)=K^{-2}\sum_k I_k=a_0/K$.  For the first harmonic, the cosine and sine weights in Eq.~\eqref{eq:fourier-estimators} give
\begin{equation*}
 \begin{aligned}
  \Var(\widehat c)
  &=\frac{4}{K^2}\sum_k I_k\cos^2\theta_k
   =\frac{2}{K^2}\sum_k I_k(1+\cos 2\theta_k),\\
  \Var(\widehat d)
  &=\frac{4}{K^2}\sum_k I_k\sin^2\theta_k
   =\frac{2}{K^2}\sum_k I_k(1-\cos 2\theta_k),\\
  \operatorname{Cov}(\widehat c,\widehat d)
  &=-\frac{4}{K^2}\sum_k I_k\cos\theta_k\sin\theta_k
   =-\frac{2}{K^2}\sum_k I_k\sin 2\theta_k.
 \end{aligned}
\end{equation*}
The remaining sums $\sum_k I_k\cos 2\theta_k$ and $\sum_k I_k\sin 2\theta_k$ are the real and imaginary parts of $\sum_k I_k e^{2\ii\theta_k}$.  Multiplying $\cos(\theta_k+\phi)$ by $e^{2\ii\theta_k}$ shifts its two complex exponentials to orders three and one.  Substitution of the full phase-dependent variance gives
\begin{equation*}
 \sum_k I_k e^{2\ii\theta_k}
 =a_0\sum_k e^{2\ii\theta_k}
 +\frac{a_1}{2}\left(e^{\ii\phi}\sum_k e^{3\ii\theta_k}
                  +e^{-\ii\phi}\sum_k e^{\ii\theta_k}\right)=0.
\end{equation*}
Both weighted sums vanish, so the covariance is zero.  Substitution of $\sum_k I_k=Ka_0$ gives the exact variances and covariance over the full range of fringe visibilities allowed by Eq.~\eqref{eq:psc},
\begin{equation}
 \Var(\widehat a_0)=\frac{a_0}{K}\equiv\sigma_0^2,\qquad
 \Var(\widehat c)=\Var(\widehat d)=\frac{2a_0}{K}\equiv\sigma^2,\qquad
 \operatorname{Cov}(\widehat c,\widehat d)=0.
 \label{eq:weighted-moments}
\end{equation}

The amplitude estimate $\widehat a_1$ is the length of the measured Fourier vector $(\widehat c,\widehat d)$.  To examine how noise affects this length, let $\Delta c=\widehat c-c$ and $\Delta d=\widehat d-d$.  For $a_1=\sqrt{c^2+d^2}>0$, the unit vectors $(c,d)/a_1$ and $(-d,c)/a_1$ define directions parallel and perpendicular to the true harmonic vector.  Projecting $(\Delta c,\Delta d)$ onto these directions gives the errors $\epsilon_{\parallel}$ and $\epsilon_{\perp}$.  Both have zero mean because $\widehat c$ and $\widehat d$ are unbiased.  Equation~\eqref{eq:weighted-moments} gives equal variances and zero covariance for $\Delta c$ and $\Delta d$.  The variance of each projection equals $\sigma^2$ times the squared length of its unit vector.  The covariance equals $\sigma^2$ times the inner product of the two unit vectors, which vanishes by orthogonality.  Thus
\begin{equation}
 \begin{gathered}
  \epsilon_{\parallel}=\frac{c\Delta c+d\Delta d}{a_1},\qquad
  \epsilon_{\perp}=\frac{-d\Delta c+c\Delta d}{a_1},\\[4pt]
  \Var(\epsilon_{\parallel})=\Var(\epsilon_{\perp})
  =\frac{c^2+d^2}{a_1^2}\sigma^2=\frac{2a_0}{K},\qquad
  \operatorname{Cov}(\epsilon_{\parallel},\epsilon_{\perp})=\frac{-cd+dc}{a_1^2}\sigma^2=0.
 \end{gathered}
 \label{eq:projected-noise}
\end{equation}
Equations~\eqref{eq:weighted-moments} and~\eqref{eq:projected-noise} are exact under the Poisson model for $K\geq4$.  At fixed $a_0$ and $K$, the standard deviation $\sigma$ of the parallel error is independent of $a_1$ and $\phi$.  This property motivates the definition $\mathrm{SNR}_1=a_1/\sigma$ in Eq.~\eqref{eq:component-snrs} even when the first harmonic approaches the noise level.

In the rotated basis, the measured harmonic vector has coordinates $(a_1+\epsilon_{\parallel},\epsilon_{\perp})$.  Its magnitude is $\widehat a_1=a_1\sqrt{1+u}$, where
\begin{equation*}
 u=\frac{2\epsilon_{\parallel}}{a_1}
   +\frac{\epsilon_{\parallel}^2+\epsilon_{\perp}^2}{a_1^2}.
\end{equation*}
At high first-harmonic SNR ($\sigma\ll a_1$), the amplitude can be expanded using $\sqrt{1+u}=1+u/2-u^2/8+O(u^3)$.  Through second order in the errors, $u^2$ contributes only $(2\epsilon_{\parallel}/a_1)^2$.  The quadratic terms in $\epsilon_{\parallel}$ therefore cancel, leaving
\begin{equation}
 \begin{aligned}
  \widehat a_1
  &=\sqrt{(a_1+\epsilon_{\parallel})^2+\epsilon_{\perp}^2}\\
  &\simeq a_1+\epsilon_{\parallel}
   +\frac{\epsilon_{\parallel}^2+\epsilon_{\perp}^2}{2a_1}
   -\frac{\epsilon_{\parallel}^2}{2a_1}\\
  &=a_1+\epsilon_{\parallel}+\frac{\epsilon_{\perp}^2}{2a_1}.
 \end{aligned}
 \label{eq:amplitude-expansion}
\end{equation}
In Eq.~\eqref{eq:amplitude-expansion}, the linear term $\epsilon_{\parallel}$ determines the leading variance of $\widehat a_1$ and has zero mean.  The quadratic term $\epsilon_{\perp}^2/(2a_1)$ produces a positive bias because $\E(\epsilon_{\perp}^2)=\Var(\epsilon_{\perp})=\sigma^2$ by Eq.~\eqref{eq:projected-noise}.  With $\bar V=a_1/a_0$ from Eq.~\eqref{eq:psc}, the leading terms are
\begin{equation}
 \begin{aligned}
  \Var(\widehat a_1)&\simeq\Var(\epsilon_{\parallel})=\sigma^2=\frac{2a_0}{K},\\
  b_{a_1}&\equiv\E(\widehat a_1)-a_1
  \simeq\frac{\E(\epsilon_{\perp}^2)}{2a_1}
  =\frac{\sigma^2}{2a_1}=\frac{a_0}{Ka_1}=\frac{1}{K\bar V}.
 \end{aligned}
 \label{eq:amplitude-taylor}
\end{equation}
At fixed $K$, the leading amplitude bias is inversely proportional to $\bar V$, in agreement with the result of Ji~\textit{et~al.}~\cite{Ji2017}.  Appendix~B uses the variance and bias in Eq.~\eqref{eq:amplitude-taylor} to evaluate the second-order shift in the mean log amplitude.

\newpage
\section*{Appendix B: Logarithmic bias at high SNR}
\setcounter{equation}{0}
\renewcommand{\theequation}{B\arabic{equation}}
\renewcommand{\theHequation}{B.\arabic{equation}}

Under the high-SNR conditions in Eq.~\eqref{eq:snr-boundary}, the Fourier moments derived in Appendix~A determine the projection biases through second order.  Consider either scan and omit the index $j$.  For $a\in\{a_0,a_1\}$, let $\delta=\widehat a-a$ denote the estimation error and $b_a=\E(\delta)$ its mean.  Since
\begin{equation*}
 \Var(\widehat a)=\E(\delta-b_a)^2=\E(\delta^2)-b_a^2,
\end{equation*}
the second moment of the error is $\E(\delta^2)=\Var(\widehat a)+b_a^2$.  Averaging the local Taylor expansion about $a>0$
\begin{equation*}
 \ln\widehat a
 =\ln a+\ln\left(1+\frac{\delta}{a}\right)
 =\ln a+\frac{\delta}{a}-\frac{\delta^2}{2a^2}
 +\frac{\delta^3}{3a^3}
 +O\!\left(\frac{|\delta|^4}{a^4}\right)
\end{equation*}
over repeated scans gives the shift in the mean logarithm,
\begin{equation*}
\begin{aligned}
 \E(\ln\widehat a)-\ln a
 &=\frac{b_a}{a}
 -\frac{\Var(\widehat a)+b_a^2}{2a^2}
 +\frac{\E(\delta^3)}{3a^3}
 +O\!\left(\frac{\E|\delta|^4}{a^4}\right).
\end{aligned}
\end{equation*}
The DC estimate is unbiased.  For the first harmonic, Eq.~\eqref{eq:amplitude-taylor} gives $b_{a_1}/a_1\simeq\sigma^2/(2a_1^2)=1/(2\mathrm{SNR}_1^2)$, so the squared relative bias is of fourth order in $\sigma/a_1$.  In both estimates, the leading error is linear in the counting noise [Eqs.~\eqref{eq:fourier-estimators} and~\eqref{eq:amplitude-expansion}].  The cubic term and the remainder therefore enter at higher orders.  Through second order, the shift is
\begin{equation}
 \E(\ln\widehat a)-\ln a
 \simeq \frac{b_a}{a}-\frac{\Var(\widehat a)}{2a^2}.
 \label{eq:log-bias-mapping}
\end{equation}
For the unbiased DC estimate, the negative curvature of the logarithm lowers $\E(\ln\widehat a_0)$ below $\ln a_0$.  For the first harmonic, Eq.~\eqref{eq:amplitude-expansion} identifies the source of each term in Eq.~\eqref{eq:log-bias-mapping}.  Noise perpendicular to the true harmonic vector raises the mean amplitude.  Noise parallel to the vector determines the leading variance and contributes a negative shift through the curvature of the logarithm.  The two contributions are
\begin{equation*}
 \frac{b_{a_1}}{a_1}\simeq\frac{\E(\epsilon_{\perp}^2)}{2a_1^2},\qquad
 -\frac{\Var(\widehat a_1)}{2a_1^2}\simeq-\frac{\Var(\epsilon_{\parallel})}{2a_1^2}.
\end{equation*}
Both noise components have zero mean and variance $\sigma^2$ [Eq.~\eqref{eq:projected-noise}], so the two terms have equal magnitudes and opposite signs.  Substituting the moments from Eqs.~\eqref{eq:weighted-moments} and~\eqref{eq:amplitude-taylor} into Eq.~\eqref{eq:log-bias-mapping} gives
\begin{equation}
 \begin{aligned}
  \E(\ln\widehat a_0)-\ln a_0
  &\simeq -\frac{a_0/K}{2a_0^2}=-\frac{1}{2Ka_0},\\
  \E(\ln\widehat a_1)-\ln a_1
  &\simeq \frac{a_0}{Ka_1^2}-\frac{2a_0/K}{2a_1^2}=0.
 \end{aligned}
 \label{eq:single-side-log-bias}
\end{equation}
The two contributions to $\E(\ln\widehat a_1)$ thus cancel through second order in each scan.

Each projection bias is the reference shift minus the sample shift [Eq.~\eqref{eq:noiseless-projections}].  For the DC component, Eq.~\eqref{eq:single-side-log-bias} gives $-1/(2Ka_{0,r})+1/(2Ka_{0,s})$.  For the first harmonic, both shifts vanish to this order.  Combining these results with $\widehat p_D=\widehat p_1-\widehat p_0$ gives
\begin{equation}
 \begin{aligned}
  b_{p_0}^{\mathrm{Taylor}}&=\frac{1}{2K}\left(\frac{1}{a_{0,s}}-\frac{1}{a_{0,r}}\right),\\
  b_{p_1}^{\mathrm{Taylor}}&=0,\\
  b_{p_D}^{\mathrm{Taylor}}&=-b_{p_0}^{\mathrm{Taylor}}.
 \end{aligned}
 \label{eq:paired-bias-assembly}
\end{equation}
The second-order dark-field bias in Eq.~\eqref{eq:highsnr-bias} thus arises entirely from the DC term.  When $a_{0,s}<a_{0,r}$, the larger downward shift in the sample log intensity leads to an underestimate of the dark-field projection.

\newpage
\section*{Appendix C: Logarithmic bias under the Rice model}
\setcounter{equation}{0}
\renewcommand{\theequation}{C\arabic{equation}}
\renewcommand{\theHequation}{C.\arabic{equation}}

The Taylor expansion leading to Eq.~\eqref{eq:single-side-log-bias} requires high first-harmonic SNR.  At low fringe visibility, the first harmonic can fall below the noise level even when each phase step records many photons.  These high counts provide the basis for the joint Gaussian approximation of $\widehat c$ and $\widehat d$ in Eq.~\eqref{eq:rice-conditions}.

The derivation applies to either scan, with the index $j$ omitted.  For a fixed number $K\geq4$ of equally spaced steps over one period, Eq.~\eqref{eq:component-snrs} gives
\begin{equation*}
 a_0=\frac{\mathrm{SNR}_0^2}{K},\qquad
 \bar V=\frac{\sqrt{2}\,\mathrm{SNR}_1}{\mathrm{SNR}_0}.
\end{equation*}
A high DC SNR and a first-harmonic SNR of order unity or smaller thus imply a large mean count per step $a_0$ and a small visibility $\bar V$.  From Eq.~\eqref{eq:psc},
\begin{equation*}
 I_k=a_0[1+\bar V\cos(\theta_k+\phi)],\qquad
 a_0(1-\bar V)\leq I_k\leq a_0(1+\bar V).
\end{equation*}
Even the minimum expected count is large in this regime.  For $I_k\gg1$, the independent Poisson counts in Eq.~\eqref{eq:poisson-counts} are approximately Gaussian,
\begin{equation*}
 Y_k\approx\mathcal N(I_k,I_k),\qquad k=0,\ldots,K-1.
\end{equation*}
This approximation retains the phase dependence of the variance.  The Fourier estimators in Eq.~\eqref{eq:fourier-estimators} are linear combinations of these counts,
\begin{equation*}
 \begin{pmatrix}\widehat c\\ \widehat d\end{pmatrix}
 =\frac{2}{K}\sum_k Y_k
 \begin{pmatrix}\cos\theta_k\\-\sin\theta_k\end{pmatrix}.
\end{equation*}
The sine and cosine weights each sum to zero, so the DC level cancels in the mean Fourier vector.  The noise variances add across independent steps.  Step $k$ contributes
\begin{equation*}
 \frac{4I_k}{K^2}\left(\cos^2\theta_k+\sin^2\theta_k\right)=\frac{4I_k}{K^2}
\end{equation*}
to the sum of the two component variances.  Since $\sum_k I_k=Ka_0$, the fraction attributable to step $k$ is $I_k/(Ka_0)$.  Even at high visibility, steps with few photons therefore contribute little to the total Fourier noise.

As linear combinations of independent, approximately Gaussian counts, $\widehat c$ and $\widehat d$ are approximately jointly Gaussian.  Their means are $c$ and $d$.  For the equally spaced phase steps considered here, the two components have equal variances and zero covariance [Appendix~A, Eq.~\eqref{eq:weighted-moments}].  Thus
\begin{equation}
 \begin{pmatrix}\widehat c\\ \widehat d\end{pmatrix}
 \approx\mathcal N\!\left(\begin{pmatrix}c\\d\end{pmatrix},\,\sigma^2\mathbf I_2\right),
 \qquad \sigma^2=\frac{2a_0}{K}.
 \label{eq:fourier-gaussian}
\end{equation}
At fixed $a_0$ and $K$, reducing the fringe visibility moves the mean Fourier vector towards the origin and leaves $\sigma^2$ unchanged.  Since $\mathrm{SNR}_1=\bar V\,\mathrm{SNR}_0/\sqrt{2}$, a sufficiently low visibility can reduce $\mathrm{SNR}_1$ below unity.  High DC SNR in both the sample and reference scans therefore justifies the Gaussian approximation in Eq.~\eqref{eq:rice-conditions} even in this regime.

Equation~\eqref{eq:fourier-gaussian} predicts a $\chi^2_2$ distribution for the squared radial error $[(\widehat c-c)^2+(\widehat d-d)^2]/\sigma^2$.  In Appendix~D, both scans have high DC SNR (Fig.~\ref{fig:appendix-a0}).  The squared radial errors follow the predicted distribution in both scans (Fig.~\ref{fig:appendix-cd}), even at $\mathrm{SNR}_{1,s}=0.63$ [Fig.~\ref{fig:appendix-a1}(a)].

To obtain the distribution of $\widehat a_1=\sqrt{\widehat c^2+\widehat d^2}$, consider the joint Gaussian density in Eq.~\eqref{eq:fourier-gaussian},
\begin{equation*}
 f_{\widehat c,\widehat d}(y,z)=\frac{1}{2\pi\sigma^2}
 \exp\!\left[-\frac{(y-c)^2+(z-d)^2}{2\sigma^2}\right].
\end{equation*}
In polar coordinates $y=\rho\cos\vartheta$ and $z=\rho\sin\vartheta$, the radial coordinate $\rho$ represents the measured amplitude.  Since $c=a_1\cos\phi$ and $d=a_1\sin\phi$,
\begin{equation*}
 (y-c)^2+(z-d)^2=\rho^2+a_1^2-2\rho a_1\cos(\vartheta-\phi).
\end{equation*}
Including the Jacobian $\rho$ and integrating over the polar angle gives
\begin{equation*}
 f_{\widehat a_1}(\rho)=\frac{\rho}{2\pi\sigma^2}e^{-(\rho^2+a_1^2)/(2\sigma^2)}
 \int_0^{2\pi}e^{\rho a_1\cos(\vartheta-\phi)/\sigma^2}\,\mathrm d\vartheta.
\end{equation*}
Integration over a full period removes the phase dependence.  The integral representation of the modified Bessel function of the first kind, $I_0(z)=(2\pi)^{-1}\int_0^{2\pi}e^{z\cos\vartheta}\,\mathrm d\vartheta$, yields the Rice density~\cite{Rice1945,Gudbjartsson1995}
\begin{equation}
 f_{\widehat a_1}(\rho)=\frac{\rho}{\sigma^2}e^{-(\rho^2+a_1^2)/(2\sigma^2)}
 I_0\!\left(\frac{\rho a_1}{\sigma^2}\right),\qquad \rho\geq0.
 \label{eq:rice-amplitude-density}
\end{equation}
The ratio $a_1/\sigma=\mathrm{SNR}_1$ determines the shape of the distribution of $\widehat a_1/\sigma$.  The Rice fit captures the skewed sample distribution [Fig.~\ref{fig:appendix-a1}(a)].  In the reference scan ($\mathrm{SNR}_{1,r}=11.64$), the Rice and Gaussian fits nearly coincide [Fig.~\ref{fig:appendix-a1}(b)].

Expressing the Rice density in terms of the squared amplitude leads to a gamma mixture whose logarithmic moments can be evaluated analytically.  In units of the total noise variance $2\sigma^2$, the true and measured squared amplitudes are
\begin{equation*}
 x=\frac{a_1^2}{2\sigma^2}=\frac{\mathrm{SNR}_1^2}{2},\qquad
 t=\frac{\widehat a_1^2}{2\sigma^2}.
\end{equation*}
For $a_1>0$, the ratio $t/x=(\widehat a_1/a_1)^2$ gives the log-amplitude bias for a single scan,
\begin{equation}
 \E(\ln\widehat a_1)-\ln a_1
 =\frac12\E\!\left[\ln(t/x)\right]
 =\frac12\left[\E(\ln t)-\ln x\right].
 \label{eq:rice-log-transform}
\end{equation}
Under the change of variable $t=\rho^2/(2\sigma^2)$, the differential $\mathrm dt=(\rho/\sigma^2)\,\mathrm d\rho$ absorbs the prefactor in Eq.~\eqref{eq:rice-amplitude-density}, and the Bessel argument becomes $2\sqrt{xt}$.  Inserting the power series $I_0(2\sqrt{xt})=\sum_{m=0}^\infty (xt)^m/(m!)^2$ gives
\begin{equation}
 f_t(t;x)=e^{-t-x}I_0(2\sqrt{xt})
 =\sum_{m=0}^{\infty}\frac{e^{-x}x^m}{m!}\frac{e^{-t}t^m}{m!},\qquad t>0.
 \label{eq:rice-gamma-series}
\end{equation}
The weights $e^{-x}x^m/m!$ form a Poisson distribution with mean $x$.  For each $m$, the second factor is a gamma density with shape $m+1$ and unit scale.  Differentiating the integral for $\Gamma(z)$ with respect to $z$ and setting $z=m+1$ gives the mean of $\ln t$ under this density,
\begin{equation*}
 \int_0^\infty\frac{e^{-t}t^m}{m!}\ln t\,\mathrm dt
 =\frac{\Gamma'(m+1)}{\Gamma(m+1)}=\psi(m+1),
\end{equation*}
where $\psi$ is the digamma function.  Averaging over the Poisson weights gives~\cite{Salvador2005,TristanVega2012}
\begin{equation*}
 F(x)\equiv\E(\ln t)=e^{-x}\sum_{m=0}^\infty\frac{x^m}{m!}\psi(m+1).
\end{equation*}

The power series in $F(x)$ has infinite radius of convergence and can be differentiated term by term.  The derivative of $e^{-x}$ contributes $-F(x)$, and differentiating $x^m/m!$ gives $x^{m-1}/(m-1)!$ for $m\geq1$.  Shifting the index of the latter sum and using the recurrence $\psi(m+2)-\psi(m+1)=1/(m+1)$ yields
\begin{equation*}
 \begin{aligned}
 F'(x)&=-F(x)+e^{-x}\sum_{m=1}^{\infty}\frac{x^{m-1}}{(m-1)!}\psi(m+1)\\
 &=e^{-x}\sum_{m=0}^{\infty}\frac{x^m}{m!}[\psi(m+2)-\psi(m+1)]\\
 &=e^{-x}\sum_{m=0}^{\infty}\frac{x^m}{(m+1)!}
 =\frac{e^{-x}}{x}(e^x-1)=\frac{1-e^{-x}}{x}.
 \end{aligned}
\end{equation*}
At $x=0$, only the term $m=0$ remains in Eq.~\eqref{eq:rice-gamma-series}.  Thus $F(0)=\psi(1)=-\gamma$, where $\gamma$ is the Euler--Mascheroni constant.  For $x>0$, the upper incomplete gamma function $\Gamma(0,x)=\int_x^\infty e^{-q}\,\mathrm dq/q$ satisfies
\begin{equation*}
 \frac{\mathrm d}{\mathrm dx}[\ln x+\Gamma(0,x)]=\frac{1-e^{-x}}{x}=F'(x).
\end{equation*}
Integration by parts isolates the finite limit at the origin,
\begin{equation*}
 \ln x+\Gamma(0,x)=(1-e^{-x})\ln x+\int_x^\infty e^{-q}\ln q\,\mathrm dq.
\end{equation*}
As $x\to0^+$, the first term vanishes and the integral tends to $\psi(1)$.  The two functions thus have the same derivative and the same limit at the origin, so
\begin{equation}
 F(x)=\E(\ln t)=\ln x+\Gamma(0,x),\qquad
 \lim_{x\to0^+}[\ln x+\Gamma(0,x)]=-\gamma.
 \label{eq:rice-log-mean-derivation}
\end{equation}
Substitution into Eq.~\eqref{eq:rice-log-transform} cancels $\ln x$ and gives the exact bias under the Rice model for any positive first-harmonic SNR~\cite{Salvador2005,TristanVega2012},
\begin{equation}
 \E(\ln\widehat a_1)-\ln a_1=\frac12[F(x)-\ln x]=\frac12\Gamma(0,x).
 \label{eq:rice-log-mean}
\end{equation}
This shift is positive and increases as the first-harmonic SNR decreases.  At high SNR, $\Gamma(0,x)\sim e^{-x}/x$, so the shift decays exponentially in $x$, consistent with the second-order cancellation in Eq.~\eqref{eq:single-side-log-bias}.

For the paired scans, $\widehat p_1=\ln\widehat a_{1,r}-\ln\widehat a_{1,s}$ [Eq.~\eqref{eq:noiseless-projections}].  The projection bias is therefore the difference between the two shifts in mean log amplitude,
\begin{equation*}
 b_{p_1}=\left[\E(\ln\widehat a_{1,r})-\ln a_{1,r}\right]
        -\left[\E(\ln\widehat a_{1,s})-\ln a_{1,s}\right].
\end{equation*}
For $j\in\{s,r\}$, Eq.~\eqref{eq:component-snrs} gives $x_j=\mathrm{SNR}_{1,j}^2/2=Ka_{0,j}\bar V_j^2/4$.  Applying Eq.~\eqref{eq:rice-log-mean} to the two logarithms and using $\widehat p_D=\widehat p_1-\widehat p_0$ yields
\begin{equation}
 b_{p_1}\simeq b_{p_1}^{\mathrm{Rice}}=\frac12\left[\Gamma(0,x_r)-\Gamma(0,x_s)\right],\qquad
 b_{p_D}^{\mathrm{Rice}}=b_{p_1}^{\mathrm{Rice}}-b_{p_0}^{\mathrm{Taylor}}.
 \label{eq:paired-rice-derivation}
\end{equation}
At high DC SNR in both scans, Eq.~\eqref{eq:paired-bias-assembly} supplies the DC term $b_{p_0}^{\mathrm{Rice}}=b_{p_0}^{\mathrm{Taylor}}$.  Together, these expressions give the log-Rice prediction in Eq.~\eqref{eq:paired-rice-bias}.

\newpage
\clearpage
\section*{Appendix D: Experimental distribution checks}

The 10~mm Al measurements test the assumptions of the Rice model [Eq.~\eqref{eq:rice-conditions}] at low first-harmonic SNR.  Each distribution pools single-scan estimates from an $8\times8$-pixel region over 256 repeats.  The scan index $j$ is omitted for both the sample and the reference.  The noise scales $\sigma_0$ and $\sigma$ are the regional averages of $\sqrt{\Var(\widehat a_0)}$ and $\sqrt{[\Var(\widehat c)+\Var(\widehat d)]/2}$, respectively, with variances evaluated across scans at each pixel.  The corresponding signal levels in Eq.~\eqref{eq:component-snrs} are the regional averages of the mean DC estimate $\langle\widehat a_0\rangle$ and the magnitude of the mean Fourier vector $\sqrt{\langle\widehat c\rangle^2+\langle\widehat d\rangle^2}$, where angle brackets denote averages over scans.

\begin{figure}[htbp]
 \centering
 \includegraphics[width=0.90\linewidth]{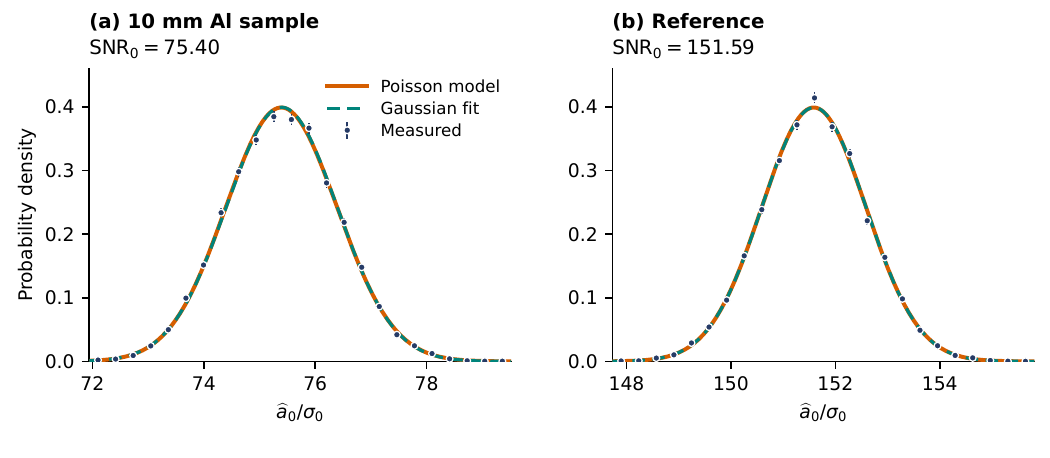}
 \caption{(color online) Normalized DC estimates $\widehat a_0/\sigma_0$ for (a) the 10~mm Al sample and (b) the reference.  Each pixel's distribution was shifted to the regional mean before pooling.  The solid and dashed curves show the Poisson model with effective mean count $\mathrm{SNR}_0^2$ and the Gaussian fit, respectively.  In this figure and Fig.~\ref{fig:appendix-a1}, the error bars reflect the square root of each bin count scaled to probability density.}
 \label{fig:appendix-a0}
\end{figure}

\begin{figure}[htbp]
 \centering
 \includegraphics[width=0.90\linewidth]{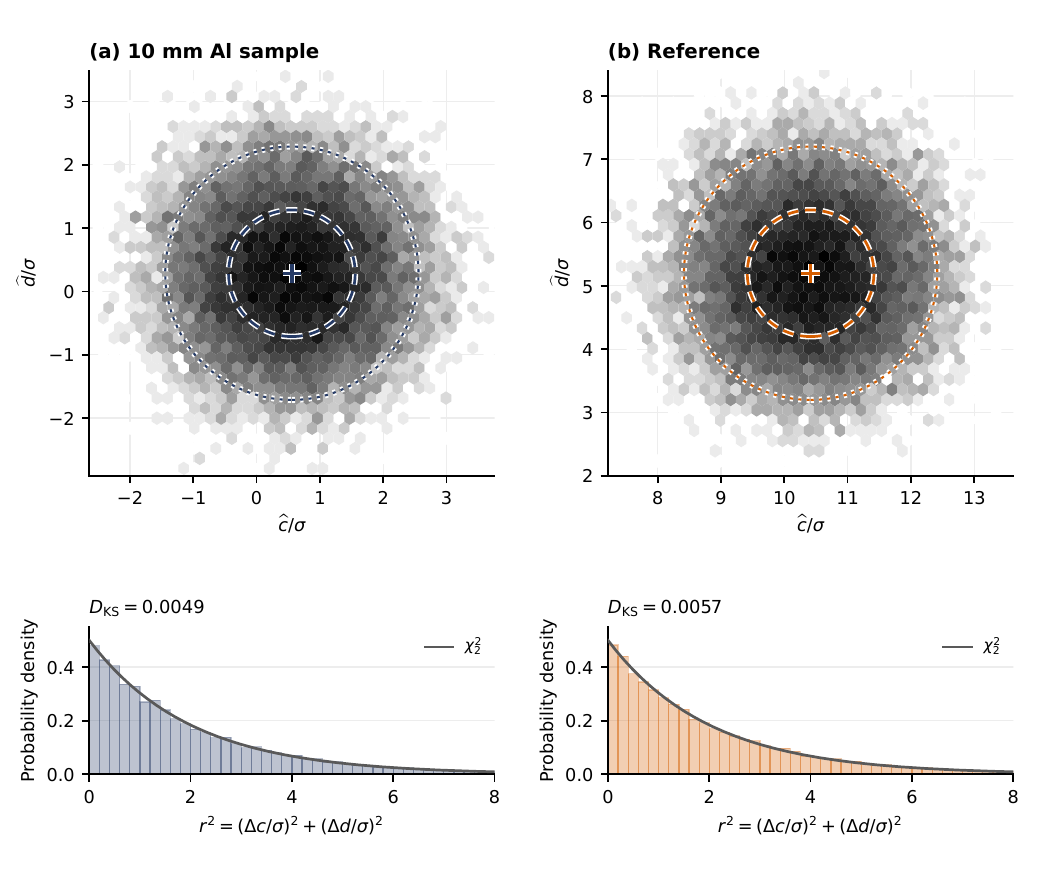}
 \caption{(color online) Normalized Fourier components for (a) the 10~mm Al sample and (b) the reference.  The upper panels show $(\widehat c,\widehat d)/\sigma$ after shifting each pixel's distribution to the regional mean (cross).  The circles have radii of one and two.  The lower panels compare $r^2=[(\Delta c)^2+(\Delta d)^2]/\sigma^2$ with the $\chi^2_2$ distribution.  Here $\Delta c$ and $\Delta d$ are deviations from the pixelwise scan means and $D_{\mathrm{KS}}$ is the Kolmogorov--Smirnov distance.}
 \label{fig:appendix-cd}
\end{figure}

\begin{figure}[htbp]
 \centering
 \includegraphics[width=0.90\linewidth]{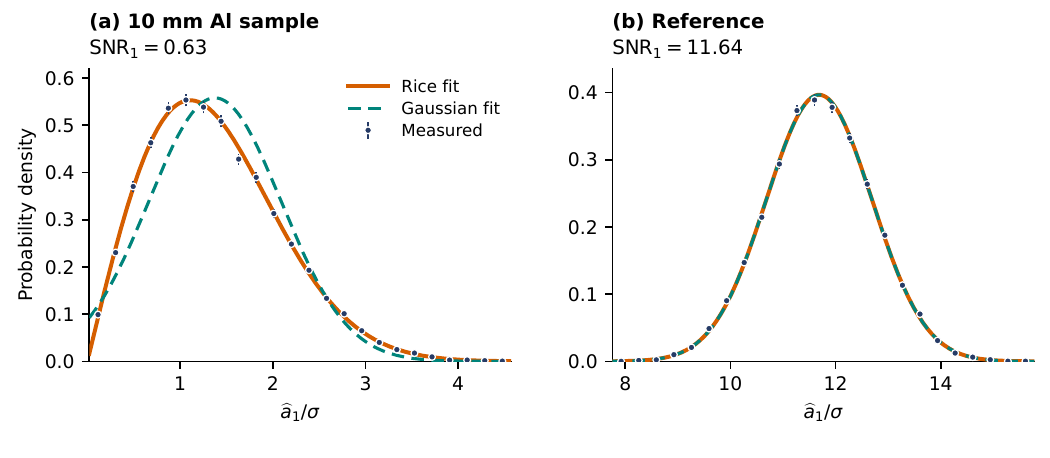}
 \caption{(color online) Normalized first-harmonic amplitudes $\widehat a_1/\sigma$ calculated before centring the Fourier components.  (a) For the 10~mm Al sample, $D_{\mathrm{KS}}$ is $0.0051$ for the Rice fit (solid) and $0.0484$ for the Gaussian fit (dashed).  (b) For the reference, the corresponding distances are $0.0034$ and $0.0035$.}
 \label{fig:appendix-a1}
\end{figure}

Both scans exhibit high DC SNR (Fig.~\ref{fig:appendix-a0}) and nearly isotropic Gaussian fluctuations in the Fourier components $\widehat c$ and $\widehat d$ (Fig.~\ref{fig:appendix-cd}).  In the sample scan, the magnitude of the mean Fourier vector is smaller than $\sigma$, and the Rice fit captures the skewed distribution of $\widehat a_1$ [Fig.~\ref{fig:appendix-a1}(a)].  In the reference scan, the magnitude greatly exceeds $\sigma$, and the Rice and Gaussian fits nearly coincide [Fig.~\ref{fig:appendix-a1}(b)].  Equation~\eqref{eq:rice-log-mean} thus predicts a larger positive shift in the mean log amplitude for the sample than for the reference.  This difference explains the underestimation of both the first-harmonic and dark-field projections [Eq.~\eqref{eq:paired-rice-bias}].

\FloatBarrier
\end{document}